\RequirePackage[table]{xcolor}
\documentclass[9pt,journal,twoside,web]{ieeecolor}
\usepackage{generic}
\usepackage{cite}
\usepackage{amsmath,amssymb,amsfonts}
\usepackage{graphicx}
\usepackage{textcomp}

\usepackage{array,tabularx,booktabs,xltabular}
\usepackage{etoolbox,placeins}
\usepackage{url}

\makeatletter
\let\NAT@parse\undefined
\makeatother

\usepackage[hidelinks]{hyperref}

\hypersetup{
    pdftitle={Soft Wearable Robots for Trunk
    Postural Control: A Review Linking Robot
    Design to Wearer Benefit},
    pdfauthor={Merium Fazal Abbasi, Marwah Basuhai,
    Yasmine Khattab, Gregory S. Chirikjian, Ke Wu,
    Kinda Khalaf},
    pdfsubject={Preprint -- Methodological Review},
    pdfkeywords={Soft wearable robots,
    postural control, human-robot interaction,
    biomechanics, rehabilitation, TRACE}
}

\definecolor{reviewgreen}{RGB}{45,105,85}

\def\BibTeX{{\rm B\kern-.05em{\sc i\kern-.025em b}\kern-.08em
    T\kern-.1667em\lower.7ex\hbox{E}\kern-.125emX}}

\makeatletter

\makeatletter
\patchcmd{\@maketitle}
  {\sublargesize\sf\@author\centerline\@specialpapernotice\par}
  {\sublargesize\sf\@author\@specialpapernotice\par}
  {}{\PackageError{RBME}{Unable to apply special-paper notice fix}{}}
\makeatother
\begin{document}
\bstctlcite{RBMEFormattingControl}
\title{Soft Wearable Robots for Trunk Postural Control: A Review Linking Robot Design to Wearer Benefit}

\author{
Merium Fazal Abbasi$^{1}$,
Marwah Basuhai$^{1}$,
Yasmine Khattab$^{2}$,\\
Gregory S. Chirikjian$^{1}$,
Ke Wu$^{1}$,
and Kinda Khalaf$^{2}$%
\thanks{This work has been submitted to the IEEE
for possible publication. Copyright may be
transferred without notice, after which this
version may no longer be accessible.}
\thanks{%
$^{1}$Robotics, Division of Computing and Mathematical Sciences,
Mohamed bin Zayed University of Artificial Intelligence
(MBZUAI), Abu Dhabi, United Arab Emirates.}
\thanks{$^{2}$Biomedical Engineering, Khalifa University (KU),
Abu Dhabi, United Arab Emirates.}
\thanks{Corresponding author: Merium Fazal Abbasi\\
\mbox{(merium.abbasi@mbzuai.ac.ae).}%
}
}
\specialpapernotice{(Methodological Review)}

\maketitle
\begin{abstract}
Trunk postural control is required to maintain alignment and adapt
movement during rehabilitation, spinal care, and physically demanding
activity. Soft wearable robots are being developed to provide
adjustable assistance while preserving mobility, yet the relationship
between intended action, delivered body action, and wearer benefit has
not been synthesized across postural purposes. A scoping review with
methodological analysis was conducted on 60 reports representing
47 device families identified through five databases and citation
and hand searching. Postural needs, mechanical actions, intervention
justification and delivery, human-factor evaluation, and
benefit--burden correspondence were examined.
Different robot--wearer roles were identified for corrective loading,
task support, sensory cueing, and balance perturbation. Among 37
benefit-evaluating configurations, mechanical delivery was directly
supported in 3 and partially supported in 34. Human-factors
provisions were reported more frequently than wearer assessments;
corresponding burden evidence was not established for 23
configurations. The evidence therefore did not consistently connect
delivered action to postural benefit or value in use. Trunk Robot
Assessment and Connected Engineering (TRACE) is proposed to pair
design decisions with the evidence required to verify delivery,
assess wearer response, and judge value in use.
\end{abstract}

\begin{IEEEkeywords}
Human--robot
interaction, methodological review, postural control,
scoping review, soft wearable robots.
\end{IEEEkeywords}

\section{Introduction}
\label{sec:trunk_intro}

\IEEEPARstart{T}{runk} postural control is the ability to maintain or
adjust trunk alignment and equilibrium during sitting, standing, and
activity~\cite{inMassion,inHorak}. Its importance is evident across
health and work. After stroke, impaired trunk control is associated
with functional dependence, and early trunk performance can predict
later recovery of daily activities~\cite{inVerheyden06,inVerheyden07}.
In spinal care, bracing can reduce progression to the surgical
threshold in adolescents with high-risk idiopathic scoliosis
\cite{inWeinstein,inLuo}. In occupational settings, repeated lifting
and bending can impose substantial physical demands on the back
\cite{inToxiri}. Low back pain adds a large population burden,
affecting an estimated 619 million people in 2020 and remaining the
leading cause of disability worldwide~\cite{who2023lowbackpain}.

These situations involve different goals. A person
recovering from neurological impairment may need help producing or
regaining movement~\cite{inThijs}; a person with spinal deformity may
need alignment correction~\cite{inLuo}; and a worker may need
assistance that reduces physical demand while preserving task
performance~\cite{inToxiri}. They nevertheless share a design challenge: assistance must influence
trunk mechanics while preserving the movement required by the task
\cite{inMassion,inDean1}. Soft
wearable robots address this challenge through compliant materials,
flexible transmission, and body-conforming structures
\cite{inThalman,inXiloyannis}. Flexible spinal orthoses and
garment-based systems can therefore provide adjustable support while
accommodating trunk motion~\cite{mak2021orthoses}. These properties make soft wearable robots promising for trunk
assistance, but their relevance depends on how the resulting support
is evaluated during use.

The value of wearable assistance depends on more than the mechanism
itself. Occupational exoskeleton studies have reported changes in
back loading together with changes in task performance, user
satisfaction, and effects elsewhere in the body
\cite{kermavnar2021back}. These findings motivate evaluations that
consider the task and the wearer together~\cite{benchmark}. They
also reflect the priorities reported by prospective users, including
comfort, adjustment, and independent operation
\cite{baltrusch2020perspectives}. The central review question is whether a device can deliver the
intended mechanical action, improve the relevant postural outcome,
and remain acceptable under its intended conditions of use.

\begin{figure*}[!t]
    \centering
    \includegraphics[width=\textwidth]
    {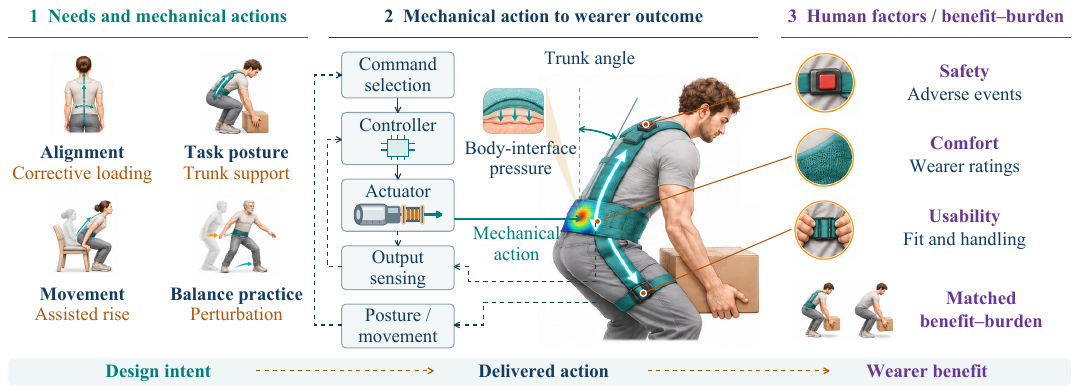}
    \caption{Scope and analytical objectives of the review.
(1) Map postural needs (blue) to mechanical actions (ochre),
including perturbation for balance recovery practice.
(2) Assess mechanical action transmitted through wearable
attachments to the body and its relationship to wearer outcomes.
(3) Examine safety, comfort, and usability, and compare benefits
and wearing burdens under corresponding conditions.
Blue dashed paths indicate sensing where implemented;
bottom dashed arrows denote evidence connections to examine,
not established effects. Illustrations are conceptual,
not study data or demonstrated outcomes.}
\label{fig:review_scope}
\end{figure*}

Existing reviews provide important foundations for this field.
Broad reviews of soft wearable robotics describe actuation methods,
physical interfaces, construction strategies, and applications across
anatomical regions~\cite{inThalman,inXiloyannis}. Focused engineering
syntheses also examine particular interaction modes, including
on-body compression~\cite{compression}. Other reviews begin with a
specific application, such as scoliosis bracing, back-support
exoskeletons, occupational assistance, or spinal biofeedback
\cite{inLuo,back,kermavnar2021back,battis2024spine}. Methodological
reviews have examined functional validation and benchmarking for
exoskeletons and wearable robots~\cite{inPesenti,benchmark}, while a
recent narrative review connected mechanical architecture, sensing,
control, and clinical evidence in soft wearable rehabilitation
robots~\cite{piyathilaka2026intelligent}.

These contributions clarify available technologies, applications,
and measurement approaches. Their primary organizing units,
however, are technology, application, or evaluation method. They do
not consistently examine the same evidence connections across the
different postural purposes addressed by soft trunk wearables.
Consequently, it remains unclear whether reported interventions
delivered the intended mechanical action at the body, whether that
action was associated with the expected wearer response, and whether
the resulting benefit was demonstrated under acceptable conditions
of use.

Accordingly, this review combines a scoping review with a
methodological analysis of device evaluation~\cite{inMunn}. It maps
the postural needs addressed by soft wearable robots and the
mechanical actions used to address them.
It then examines whether evaluations connect intervention selection
to mechanical delivery, wearer response, and intended postural
benefit. Finally, it considers how safety, comfort, usability, and
wearing burden are assessed, including whether benefits and burdens
are evaluated under corresponding conditions.
The review therefore has three objectives:

\begin{enumerate}
\item Map the trunk postural needs addressed by soft
wearable robots and the mechanical actions they use.

\item Assess how intervention targets are justified and whether the evidence connects mechanical delivery to wearer response and intended postural benefit.

\item Examine how safety, comfort, and usability are
evaluated, and whether benefits and wearing burdens
are compared under corresponding conditions.
    
\end{enumerate}

The scope and analytical objectives of the review
are summarized in Fig.~\ref{fig:review_scope}.
Together, these objectives follow a single analytical path: from
the postural need and intended mechanical action, to the action
delivered at the body, the resulting wearer response, and the
conditions under which the benefit is obtained. By treating
mechanical delivery, wearer response, benefit, and burden as
connected evidence, this review identifies which relationships have
been established, where evidence remains incomplete, and how future
studies can provide more informative evaluations. This analysis
provides the basis for the TRACE framework proposed in
Section~\ref{subsec:discussion_design_evidence}.

\section{Materials and methods}
\label{sec:methods}

The study was conducted as a methodological review using
a scoping-review framework informed by JBI guidance
\cite{jbi} and reported using PRISMA-ScR~\cite{prisma}.
Device designs and evaluation approaches were mapped.
Evidence linking intended function, mechanical delivery,
and wearer outcomes was examined. Safety, comfort, and
usability assessments were also examined, together with
whether benefits and wearing burdens were evaluated
under comparable conditions.

The review scope was organized using the population, concept,
and context (PCC) framework. \textbf{Population} referred to the intended
wearers, including healthy individuals and people with conditions
affecting trunk posture. Human testing was not required for
inclusion. \textbf{Concept} was commanded mechanical interaction
with the trunk through a soft or primarily soft hybrid wearable
robot, as operationalized in the eligibility criteria.
\textbf{Context} encompassed seated, standing, and dynamic tasks,
without restriction to laboratory, clinical, or everyday settings.

\begin{table*}[!t]
\centering
\caption{Operational definitions adopted in the review}
\label{tab:operational_definitions}
\small
\setlength{\tabcolsep}{5pt}
\renewcommand{\arraystretch}{1.15}
\begin{tabularx}{\textwidth}{@{}
>{\raggedright\arraybackslash}p{0.18\textwidth}
>{\raggedright\arraybackslash}X
>{\raggedright\arraybackslash}X@{}}
\toprule
\textbf{Term} &
\textbf{Meaning in this review} &
\textbf{Illustrative lifting example} \\
\midrule

User need/task requirement &
A difficulty, desired capability, or task demand
for which an intervention is sought in a specified
context. &
Difficulty maintaining the required trunk position
during repeated lifting. \\

Intended device function &
The role for which the device is designed in
addressing the identified need or requirement. &
Support for maintaining trunk position during
lifting. \\

Mechanical action at the body &
The loading, movement constraint, or mechanical
stimulus applied by the device to the wearer,
characterized by its magnitude, direction,
location, and timing. &
An extension moment applied through tension
between upper-body and thigh attachments. \\

Mechanical delivery &
The mechanical action actually received at the
body under specified conditions of use, considered
in relation to the intended action. &
The extension moment established from transmitted
force and its moment arm during lifting. \\

Wearer response &
A physiological, biomechanical, perceptual, or
behavioral response associated with device use.
Expected and observed responses are distinguished. &
A change in back-muscle activity, trunk movement,
or perceived effort during lifting. \\

Intended benefit &
A favorable effect sought for the wearer or task
in relation to the identified need. &
Less demanding lifting while the required trunk
position and task performance are maintained. \\

Outcome measure &
A defined variable and measurement procedure
used to assess a wearer response or evaluate
a benefit claim. &
Normalized back-muscle activity, trunk angle,
perceived exertion, and task completion under
specified comparison conditions. \\

\bottomrule
\end{tabularx}
\end{table*}

\subsection{Operational Definitions and Analytical Framework}
\label{subsec:operational_definitions}

For this review, a \textit{soft wearable robot} was defined as a
body-worn system in which commanded changes in mechanical action were
produced or transmitted through soft or compliant structures. This
operational definition was informed by descriptions of soft robotic
suits and their physical interfaces~\cite{inXiloyannis,inThalman}.
Systems combining compliant and rigid components were classified as
\textit{hybrid wearable robots}. A hybrid system was considered
\textit{primarily soft} when compliant elements materially generated or
transmitted the trunk interaction. It was considered
\textit{rigid-dominant} when rigid mechanisms generated or transmitted
the action and soft elements served only as covering, padding, or
attachment.

An \textit{active mechanism} used powered actuation to change force,
pressure, tension, shape, or stiffness during use. A \textit{passive
mechanism} generated support or resistance through elastic or structural
elements without powered actuation. A device combining passive
load-bearing elements with powered switching or actuation was classified
as hybrid. \textit{Operational sensing} referred to measurements used to select,
regulate, or monitor the device action during operation. \textit{Outcome
sensing} referred to measurements used to assess the wearer's response,
postural outcome, or benefit. The same sensor could serve either role,
or both, depending on how it was used in the reported configuration.

The definitions in Table~\ref{tab:operational_definitions}
were adopted to distinguish user needs, device functions,
mechanical actions, and wearer outcomes. They were
informed by need-led design methods
\cite{davila2019mosar}, the distinction between physical
interaction and its consequences
\cite{massardi2022interaction}, and approaches linking
measured performance to user goals
\cite{torricelli2020benchmarking}. Mechanical interaction refers here to the physical
coupling between device and wearer, through which
forces are exchanged and their movements influence
one another~\cite{massardi2022interaction,inYandell}.
General terms are provided for mechanically interacting
wearable robots and illustrated through a hypothetical
trunk-support device. In this review, user needs and
task requirements were considered specifically in
relation to trunk posture and balance.

In the lifting example, actuator force would need to
be related to the force transmitted through the worn
attachments and its moment arm to establish the
extension moment applied to the trunk
\cite{massardi2022interaction,inYandell}.
Reduced back-muscle activity would be measured as
a wearer response. The intended benefit would be
supported if muscular demand were reduced while
the required trunk position and lifting performance
were maintained, compared with the same task
performed without assistance
\cite{torricelli2020benchmarking}.

\subsection{Databases and systematic search}

Scopus, Web of Science Core Collection, PubMed,
IEEE Xplore, and ACM Digital Library were searched
through their native interfaces on 16--17 November
2026. English-language articles first
published from 2016 through the database search in November 2026 were
considered. Search strategies, recorded limits, dates,
and export provenance are provided in Supplementary
Tables S1--S3 and Section 8 of the supplementary
methods. Five rounds of backward and forward
citation searching were conducted through OpenAlex
on 22--23 November 2026. Additional reports known to 
the reviewers were also assessed. Supplementary identification
routes, candidate decisions, and dated requests
are documented in Tables S4--S6.

\subsection{Selection criteria}

Eligibility was determined using the operational
definition above and the following four criteria.

\begin{enumerate}
\item \textbf{A clear trunk-control purpose.}
The device was intended to maintain, correct, stabilize, or train
thoracic, lumbar, or lumbopelvic posture or balance. Devices for
lifting, reaching, walking, or transfers required a trunk-control
aim beyond reducing effort or muscle loading. Measuring trunk
motion only to trigger assistance was insufficient.

\item \textbf{A soft wearable mechanism.}
The device met the operational definition of a soft or
primarily soft hybrid wearable robot. Rigid-dominant
devices were excluded. Remote pumps and power supplies
were allowed, but devices relying on a chair or external
frame for stabilizing forces were excluded.

\item \textbf{Mechanical action adjustable during use.}
A wearer, therapist, or controller could command changes in force,
tension, pressure, shape, or stiffness to assist or guide trunk
posture, including mechanical cues prompting voluntary adjustment.
Fixed braces, passive supports adjusted only during fitting,
sensing-only devices, and visual, auditory, or vibration-only
reminders were excluded.

\item \textbf{Original evidence for a defined device.}
Reports presented an original design, analysis, simulation,
bench test, or human evaluation. Component and control studies
were eligible when explicitly linked to the postural function
of a device meeting the first three criteria. Generic materials
or motion-classification studies, and suggested applications
without a defined qualifying device, were excluded.
\end{enumerate}

No restrictions were imposed on age, health status, or setting.
Reports meeting the above criteria were eligible regardless of
publication length or track, provided sufficient detail was
available to assess eligibility. Abstract-only or insufficiently
detailed reports, reviews, and publication notices were excluded.
Human testing, autonomous control, statistically significant
improvement, and retained learning were not required.
Indirect outcomes, including muscle activity, did not preclude
inclusion; their relevance to the stated trunk-control objective
was assessed during synthesis.

Database records were deduplicated using identifiers and titles. Indexed language, publication type, retraction status, and year of first publication were checked before topical screening. A 25-record calibration exercise was used to refine and agree on the eligibility criteria. Two reviewers, Merium Fazal Abbasi (MFA) and Marwah Basuhai (MB), then independently screened the titles and available abstracts of 12,191 records. Before reconciliation, they
agreed on 11,193 records (91.8\%), predominantly joint exclusions
($n=10{,}906$); 287 records were advanced by both reviewers and 998
required reconciliation. Chance-corrected agreement was lower
(Cohen's $\kappa=0.331$) because most records were excluded by both
reviewers, so 87.8\% agreement was expected from their decision
rates alone. One reviewer advanced more records than the other
(1,148 vs 424). All 998 disagreements were resolved by discussion
and consensus, with further clarification of the eligibility criteria. 

\begin{figure*}[!t]
    \centering
    \includegraphics[width=\textwidth]{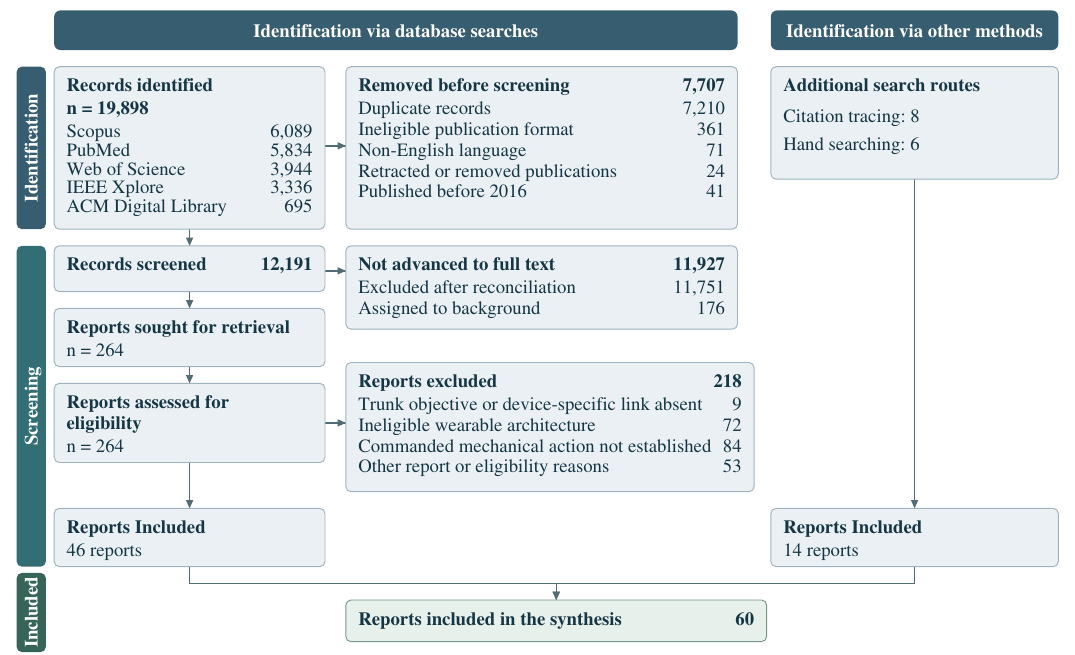}
    \caption{PRISMA flow diagram for study identification, screening, and selection. Primary full-text eligibility decisions and exclusion categories are detailed in Supplementary Table S11.}
    \label{fig:study_selection}
\end{figure*}

Following reconciliation, 440 records were retained for further consideration. Of these, 176 were assigned to the background literature, primarily because they were review articles. The remaining 264 reports underwent full-text eligibility assessment, resulting in 46 inclusions. Five rounds of backward and forward citation searching contributed eight additional eligible reports. Hand searching and reconsideration of previously identified reports contributed six further reports. Overlap between identification routes was reconciled so that each report was counted once. The final primary synthesis therefore comprised 60 reports: 46 from database screening and 14 from supplementary identification. The search procedures, screening decisions, eligibility assessments, and reasons for exclusion are documented in Supplementary Tables S7--S15 and the project's Open Science Framework (OSF) repository (\url{https://doi.org/10.17605/OSF.IO/KYAUV}).

\subsection{Data Extraction and Analysis}
\label{subsec:data_extraction}

A structured extraction form was piloted on six reports.
Data were extracted by MFA and
verified against the full texts by MB. Postural
purpose, device architecture, sensing and control,
mechanical delivery, human assessments, and outcomes
were recorded with source locations
(Supplementary Tables S16--S32). Source identities and locators
are consolidated in Supplementary Table S53, and
intervention-selection records are provided in Supplementary
Table S54.

A \textit{report} was defined as an individual publication
and a \textit{configuration} as the device version and
arrangement described or evaluated. Reports and
configurations were tracked separately because one report may
describe more than one configuration, while the same
configuration or experiment may be reported in more than one
publication. Configurations were
grouped into a \textit{device family} when continuity
of the core actuation, transmission, and body interface
was documented. Shared authorship or application alone
was insufficient. Research relationships were retained
across separate families. An \textit{evaluation} was
defined as a documented simulation, technical test,
calibration, or human assessment. Configurations were
linked to evaluations, comparisons, and outcomes.
Devices reported without an evaluation were retained
as design-only appraisal units.

A claim-specific framework was developed during synthesis
and piloted on seven evaluations from six reports.
Four relationships were assessed using the definitions
in Table~\ref{tab:operational_definitions}.

\begin{enumerate}
\item \textit{Target-selection basis.}
Was the action, setting, or experimental range justified
for the stated purpose, postural need, and intended function?

\item \textit{Mechanical delivery.}
Was the intended action at the body established under
the evaluated conditions?

\item \textit{Wearer-response linkage.}
Was the measured response linked to the tested
intervention condition?

\item \textit{Benefit assessment.}
Was the intended benefit examined through appropriate
outcomes, comparisons, and assessment timing?
\end{enumerate}

Relationships were coded as \textit{supported} when
sufficient evidence was provided for the stated claim,
\textit{partially supported} when relevant evidence
left a connection unresolved, \textit{not established}
when an evidential basis was absent, or \textit{outside
the evaluated scope} when the relationship was not
addressed by the evaluation purpose. Evidence coverage
was assessed irrespective of effect direction or
statistical significance.

Target selection was judged against the evaluated claim.
Individual clinical optimization was not required for
a justified exploratory range, and calibration was
distinguished from intervention-setting selection.
Delivery required measurements during wear or a validated
relationship between device output and body action.
Response linkage was assessed separately.
Codes were assigned by MFA and checked by MB
(Supplementary Tables S40--S44).

Methodological appraisal accompanied the relationship
judgments. Evaluation context, measurement validity,
comparator adequacy, sample size, outcome relevance,
and timing were recorded to define the scope of
interpretation. Technical performance, direct
trunk-posture measures, and indirect wearer outcomes
were distinguished. The appraisal concerned evidence
coverage and methodological limitations rather than
formal risk of bias or a numerical maturity score
(Supplementary Tables S43 and S52).

Design provisions were distinguished from human
assessments. Benefit--burden comparisons were examined
for corresponding participants, configurations,
settings, tasks, and exposure. Assistance state,
including withdrawal and residual support, was recorded
(Supplementary Tables S36--S39 and S45--S48).

Findings were synthesized descriptively by intended
function, task, and assessment condition. Units,
denominators, and non-exclusive categories were specified.
Shared experiments were not counted as independent
evidence, and evidence was not transferred between
configurations to complete missing relationships.
Missing information was distinguished from documented
absence. Heterogeneity in devices, protocols, and
outcomes precluded pooled effect estimation.

\begin{figure*}[!t]
    \centering
    \includegraphics[width=\textwidth,height=1\textheight,
        keepaspectratio]{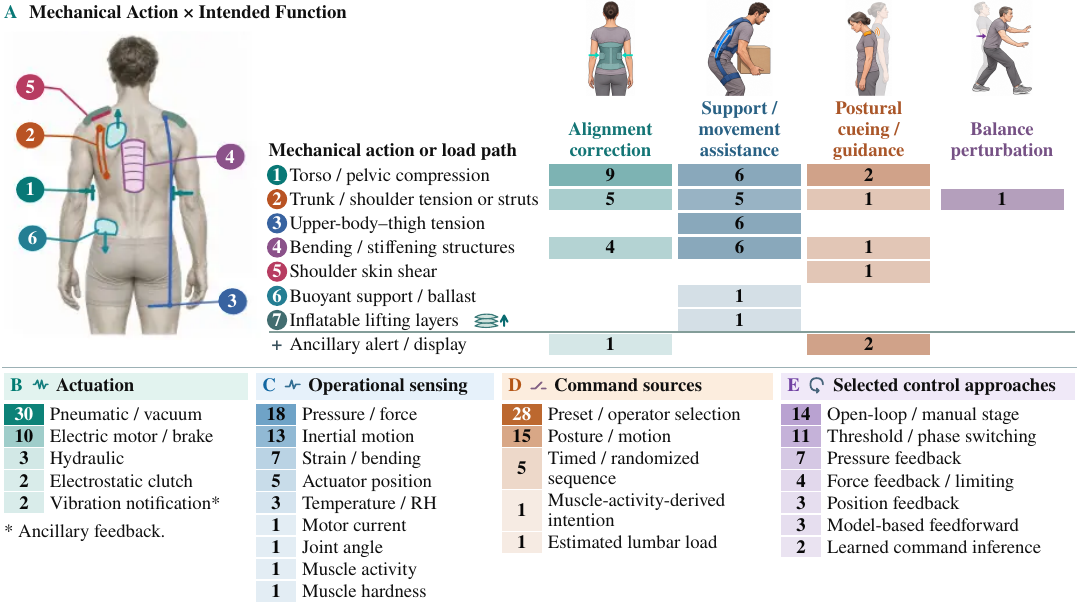}
    \caption{Engineering characteristics of 47 device families
across 60 report-specific configurations. (A) Mechanical
actions by principal intended function, including proposed
arrangements. (B--E) Implemented actuation, operational
sensing, command sources, and selected control approaches.
Counts are non-exclusive at family level. Blank cells
indicate no documented pairing. Outcome-only sensors
are excluded. Family-level counts, category assignments, and counting rules are provided in Supplementary Tables S33--S35.}
    \label{fig:device_family_overview}
\end{figure*}

\section{Mapping and Characterization of Soft Trunk Wearables}
\label{sec:mapping}

The study-selection process is summarized in
Fig.~\ref{fig:study_selection}. The review included
60 reports representing 47 device families and
60 report-specific configuration records.
Of these reports, 47 (78\%) were published in
2022--2026 and 13 (22\%) in 2017--2021.
The families are organized by principal intended
function in Table~\ref{tab:device_inventory}, alongside
their mechanical actions, control approaches, and
reported evaluations.
To address the first objective, this section maps the
postural needs targeted by the reviewed systems to their
intended mechanical actions, load paths, and control
arrangements.

\begin{table*}[!tp]
\centering
\caption{Intended functions, mechanical actions, control, and evaluations of 47 trunk-wearable device families across 60 reports.}
\label{tab:device_inventory}
\begingroup
\fontsize{8}{8.5}\selectfont
\setlength{\tabcolsep}{3pt}
\renewcommand{\arraystretch}{0.96}
\definecolor{InventoryBand}{HTML}{EAF0F3}
\begin{tabularx}{\textwidth}{@{}>{\hsize=1.08\hsize\linewidth=\hsize\raggedright\arraybackslash}X >{\hsize=1.13\hsize\linewidth=\hsize\raggedright\arraybackslash}X >{\hsize=1.04\hsize\linewidth=\hsize\raggedright\arraybackslash}X >{\hsize=.75\hsize\linewidth=\hsize\raggedright\arraybackslash}X@{}}
\toprule
\textbf{Device family / reports} & \textbf{Actuation and body action} & \textbf{Control approach} & \textbf{Reported evaluation} \\
\midrule
\rowcolor{InventoryBand}\multicolumn{4}{@{}l}{\strut\textbf{Alignment correction (17 families)}} \\
Pressure-adjustable orthosis~\cite{lin2020} & Pneumatic; bladder compression & Pressure feedback & H: RCT \\
Two-stage smart scoliosis brace~\cite{sivamani2026r1} & Pneumatic + vibration; warning; cuff compression & Posture threshold; staged activation & B; H unclear \\
Soft bending brace actuator~\cite{chen2020r141} & Pneumatic; asymmetric pad bending & Prescribed pressure & B: component \\
Pneumatic corrective girdle~\cite{ye2023r163} & Pneumatic; three-pad loading & Pressure feedback & H: fitting, wear \\
Smart-padding nighttime brace~\cite{lei2024r220} & Pneumatic; corrective pad loading & MRI-guided setting; feedback NR & B; H: imaging \\
Dual-channel smart orthosis~\cite{shi2025r229,zhu2025r236} & Pneumatic; airbag loading & Pressure threshold/app; force PID & B; H: cases\textsuperscript{a} \\
Adjustable-ring orthosis~\cite{gan2025r232} & Pneumatic + motor; pad loading; ring positioning & Force and position PID & B; H: force, cases \\
Negative-pressure corrector~\cite{asadullah2021r33} & Fluid withdrawal (proposed); spine straightening & Flex/IMU threshold (proposed) & Design report \\
Air-driven corrector~\cite{asadullah2022r243} & Pneumatic; skeleton straightening & Manual inflation; automation proposed & B \\
Water-driven corrector~\cite{ijaz2023} & Hydraulic McKibben; back/shoulder retraction & Flex-angle threshold; timed activation & H: posture \\
Active soft TSA brace~\cite{ali2021r43,ali2022r148,ali2022r248} & Motor/TSA; four-band corrective loading & Encoder-based control; actuator model\textsuperscript{b} & S; B \\
Pressure-control brace~\cite{lakshmi2018r260} & Pneumatic; lateral compression & Pressure feedback & B \\
Three-channel pressure brace~\cite{bansode2017} & Pneumatic; three-bladder loading & Independent pressure regulation & H: wear, pressure \\
MRI-guided flexible brace~\cite{ye2026} & Pneumatic; three-pad loading & Pressure PID; MRI target & B; H: imaging \\
XoMuscle kyphosis brace~\cite{tong2024r95} & PAM; shoulder retraction & NR & H: posture\textsuperscript{c} \\
Shoulder-retraction corset~\cite{coada2025} & PAM; shoulder retraction & Posture threshold / timer & H: posture \\
ExoSpine~\cite{xie2022exospine} & PAM; upper-back repositioning & Bend-sensor-triggered valves & H: cervical proxy\textsuperscript{i} \\
\addlinespace[1pt]
\rowcolor{InventoryBand}\multicolumn{4}{@{}l}{\strut\textbf{Postural support and movement assistance (24 families)}} \\
Infant posture-transition suit~\cite{paezgranados2021r12} & Pneumatic; sequential lifting & Valve switching; passive sequencing & B; P: dummy \\
TsubaQ spine-support concept~\cite{ahmed2026r124} & Pneumatic (proposed); origami spinal support & AI (proposed) & Concept \\
Muscle Suit Every~\cite{yoshida2025r133} & PAM; thigh-anchored extension & Manual precharge / compressor & H: exercise, mobility \\
TSA lower-back power suit~\cite{yao2019} & Motor/TSA; back--thigh extension & Phase switching; force limit & H: kinematics, EMG \\
Fabric-PAM X-strap garment~\cite{koo2025r211} & PAM; shoulder--waist tension & Manual on/off & B; H: EMG \\
Tendon-sheath lumbar exosuit~\cite{yang2025lumbar} & Motor/tendon; thigh--trunk extension & Activity recognition; position PID & H: movement, algorithm \\
Rehap Spine~\cite{alqurnawi2026r218} & PAM; spinal support & Estimated-length feedback & B: control \\
SpiRo flat-back assist~\cite{lee2022r234} & Motor/TSA; routed-string extension & Motor command; feedback NR & H: kinematics, EMG \\
Vertebral trunk-assist device~\cite{yase2021r250} & PAM; segmented-spine rotation & Model-based pressure command & B; H: rotation \\
VSPAM lumbar exoskeleton~\cite{wang2025r41,wang2025r42} & Pneumatic + vacuum; motion / stiffness & Preset stiffness; intention prediction; pressure feedback & B; H: movement, algorithm \\
SARE textile exosuit~\cite{zhu2023} & Hydraulic; textile-muscle assistance & Strain threshold; volume command & H: lifting, posture \\
Electroadhesive lumbar clutch~\cite{lee2024r100,lee2025clutch} & Electric clutch; belt restraint & Angle-dependent switching & B \\
Motor--pulley lumbar brace~\cite{kim2024r123} & Motor/cable; abdominal compression & Model-based target; force PID & H: calibration, biomechanics \\
Jamming chainmail support~\cite{chen2024lifting} & Vacuum; bending resistance & Posture-threshold switching & B; H: motion + model \\
Origami trunk exoshell~\cite{li2023origami,quinonesyumbla2023} & Motor brake; joint locking & Brake command; sensing validated separately\textsuperscript{g} & B; H: sensing \\
Inflatable back orthosis~\cite{govin2018r153} & Pneumatic; back/waist support & Posture-dependent inflation & B; H: biomechanics \\
Segmented lumbar airbag robot~\cite{wei2024r162} & Pneumatic (proposed); segmental support & LSTM/feedback (proposed) & S \\
Aquatic posture wearable~\cite{qin2026r205} & Air/water ballast; buoyancy; pelvic stabilization & Mode selection; timed sequence & H: pool usability\textsuperscript{h} \\
Hybrid variable-stiffness support~\cite{chen2026r210,khatavkar2025} & Vacuum/pneumatic; jamming, slack adjustment, muscle braking & Preset stiffness; slack setting/timing & B; H: lifting, balance \\
Static-sway exosuit~\cite{lee2025r3} & Pneumatic cylinders; stabilizing torque & Posture-threshold switching & H: balance, EMG \\
Bow-inspired rigidable exosuit~\cite{yoon2023r9} & Motor/TSA; switchable stiffness & Manual switching; current command & H: mechanics, lifting, motion \\
RECORE abdominal belt~\cite{nakai2023balance,nakai2025lifting} & Pneumatic; abdominal compression & Preset pressure; feedback NR & H: balance, lifting \\
Active Corset~\cite{yoshida2018corset,yoshida2022pelvic} & Motor/belt; pelvic tightening & Model-based current; fixed target & H: calibration, biomechanics \\
Hydraulic spine-like mechanism~\cite{kim2022joint} & Hydraulic; tendon-linked stiffening & Prescribed pressure; feedback NR & B; H: wear demo \\
\addlinespace[1pt]
\rowcolor{InventoryBand}\multicolumn{4}{@{}l}{\strut\textbf{Postural cueing and guidance (5 families)}} \\
Shoulder skin-deformation device~\cite{okuda2026,okuda2025r26} & Pneumatic; skin shear; pulling cue & Pressure PD & H: posture, perception\textsuperscript{d} \\
Dental Smart Belt~\cite{albaak2026r25} & Pneumatic + alerts; alert; lumbar loading & Posture threshold; timer; classifier & B; H: posture, algorithm \\
Selsyn backpack corrector~\cite{uyvico2022r222} & Motor + vibration; alert; strap retraction & Thresholds; staged activation & H: during-use logs\textsuperscript{e} \\
PosturePillar~\cite{markopoulos2020} & Pneumatic; lumbar pressure cue & Pump command; feedback NR & Prototype; no H \\
Active kinesthetic garments~\cite{vechev2022} & Electric clutch; fabric restraint & Binary clutch switching & H: mechanics, VR\textsuperscript{f} \\
\addlinespace[1pt]
\rowcolor{InventoryBand}\multicolumn{4}{@{}l}{\strut\textbf{Perturbation for balance assessment or training (1 family)}} \\
Wearable balance trainer~\cite{yamamoto2024,yamamoto2019balance,yamamoto2023reactive,ramasamy2022balance} & PAM; shoulder--pelvis perturbation & Manual/random/timed; later stability gating & H: balance, immediate post-training \\
\bottomrule
\end{tabularx}
\par\vspace{3pt}
\begin{minipage}{\textwidth}
\fontsize{8}{8.5}\selectfont\raggedright
\textbf{Key.} S, simulation; B, bench; P, physical model; H, human evaluation; NR, not reported.
PAM, pneumatic artificial muscle; TSA, twisted-string actuator; EMG, electromyography; RCT, randomized controlled trial; MRI, magnetic resonance imaging; PID/PD, proportional--integral--derivative/proportional--derivative; AI, artificial intelligence; LSTM, long short-term memory; VR, virtual reality.
\par
\textbf{Scope.} Each family is listed once by principal intended function. Features and tests may concern different configurations within a family. Testing does not establish effectiveness. Proposed features are marked. Additional functions and configuration details are retained in the extraction.
\par
\textbf{Notes.}
\textsuperscript{a}Possible shared case.
\textsuperscript{b}Position/model and contact tests; force feedback unestablished; possible shared actuator data.
\textsuperscript{c}Actuation state unclear.
\textsuperscript{d}Shared posture data; separate perception experiment.
\textsuperscript{e}Logs do not isolate cueing from powered retraction.
\textsuperscript{f}Force test used substitute strips; VR study mainly upper limb.
\textsuperscript{g}Sensing validation does not establish sensor-driven braking or assisted performance.
\textsuperscript{h}Participants wore pregnancy simulators.
\textsuperscript{i}Three participants; cervical proxy, not direct trunk alignment.
Stopping actuation need not remove passive support.
\end{minipage}
\endgroup
\end{table*}

\subsection{Applications and Intended Functions}
\label{subsec:applications_functions}

Applications were characterized by the condition,
activity, or setting addressed, whereas intended
functions were characterized by the role assigned
to the device. Four principal functions were
distinguished across the 47 families.
Alignment correction was assigned to 17 families,
postural support and movement assistance to 24,
postural cueing and guidance to five, and perturbation
for balance assessment or training to one
(Table~\ref{tab:device_inventory}).
Each family was assigned one principal function for the
descriptive counts, while additional functions were
retained in the extraction and interpretation.
Applications could overlap and included explicitly
proposed uses. The non-exclusive application distribution and report-specific application source mapping are provided in Supplementary Tables S51 and S55.

Within spinal care, alignment correction was intended
to change or maintain a specified spinal or trunk
configuration, consistent with the corrective purpose
of spinal orthoses
\cite{inLuo,lin2020,ye2026}.
An alignment-related condition could also motivate
assistance during movement. For flat-back syndrome,
SpiRo was intended to assist lumbar--pelvic movement
during activity
\cite{lee2022r234}.
A spinal condition alone therefore did not determine
whether alignment correction or movement assistance
was the principal device function.

Lifting and bending applications were commonly
associated with reducing physical workload in the
broader back-support literature
\cite{back,kermavnar2021back}.
This objective was represented in the reviewed
power-suit, textile-exosuit, and adjustable-resistance
evaluations
\cite{yao2019,zhu2023,khatavkar2025}.
Movement assistance also encompassed trunk rotation
and postural transitions
\cite{yase2021r250,paezgranados2021r12}.
Support for maintaining posture and assistance with
completing movement were retained within one broad
group, while their distinct roles were preserved
in the configuration-level extraction.
More specific use settings included dental practice
and prenatal aquatic activity
\cite{albaak2026r25,qin2026r205}.

Postural cueing was intended to prompt or guide an
adjustment by the wearer, as examined more broadly
in spine-biofeedback research
\cite{battis2024spine}.
Examples included shoulder skin-deformation cues
and staged feedback followed by strap retraction
\cite{okuda2026,uyvico2022r222}.
Balance-related applications required a different
functional distinction. Support was intended to
resist disturbances in some systems, whereas
disturbances were deliberately introduced in others
to assess or practise recovery
\cite{chen2026r210,yamamoto2023reactive}.

These assignments describe intended roles rather than
demonstrated benefit: principal function identifies what
the device was intended to do, whereas application identifies
where or under what conditions it was intended to matter.

\subsection{Mechanical Design and Actuation}
\label{subsec:engineering_characteristics}

Mechanical arrangements were characterized by the
contact region, load path, and direction of the intended
body action. Actuator type was treated as an implementation
choice within that arrangement. Figure~\ref{fig:device_family_overview}A
maps these arrangements to principal intended functions,
while panel~B summarizes the implemented actuation
technologies. This distinction is consistent with
soft-wearable reviews that treat actuation and physical
interfaces as complementary design dimensions
\cite{inThalman,inXiloyannis}.

Alignment-correction systems were constructed with
pneumatic pads or tensioned bands distributed around
the torso
\cite{lin2020,ye2026,ali2022r248}.
For postural support and movement assistance,
mechanical arrangements included upper-body--thigh
attachments, circumferential abdominal compression,
and bending-resistant structures
\cite{yao2019,zhu2023,kim2024r123,chen2024lifting}.
Other configurations were designed to displace shoulder
skin, perturb the trunk through shoulder--pelvis
attachments, lift the body through sequential inflation,
or provide buoyant support with pelvic ballast
\cite{okuda2026,yamamoto2019balance,
paezgranados2021r12,qin2026r205}.
These arrangements specify the intended contact
regions and load paths, beyond the identity
of the actuator.

Pneumatic and vacuum technologies formed the largest
implemented actuation category
(Fig.~\ref{fig:device_family_overview}B).
Positive pressure was used for corrective pad loading
and directional skin deformation, whereas vacuum
jamming was used to increase bending resistance
\cite{ye2026,okuda2026,chen2024lifting}.
Motor-driven systems likewise included tendon-based
assistance and abdominal compression
\cite{yang2025lumbar,kim2024r123}.
The same actuation category therefore encompassed
different body actions, while related support
functions were implemented through different
mechanisms. Comparisons between designs require
the actuator and its transmission arrangement
to be considered together.

Mechanical construction also affected when support
was engaged. In Khatavkar et al.'s hybrid support,
adjustable slack was used to set the trunk angle
at which resistance began
\cite{khatavkar2025}.
Movement through a selected range was permitted
before further movement was resisted.
Engagement timing could therefore be established
partly through mechanical adjustment, rather than
being determined solely by an electronic command.

\subsection{Sensing and Control}
\label{subsec:sensing_control}

Operational architectures were characterized by
the information acquired, the source of the intervention
command, and the variable regulated
(Fig.~\ref{fig:device_family_overview}C--E).
This separation distinguished measurements of wearer
or device state from information used to select
an action and feedback used to regulate its output.
Only implemented features were counted in these
panels. Sensors used solely for experimental outcome
assessment were excluded.

In the origami trunk-support robot, Hall and inertial
measurements were combined to estimate configuration,
but sensor-driven braking or assisted performance
was not established by that sensing evaluation
\cite{quinonesyumbla2023}.
Movement information was used for posture-triggered
stiffness switching in the jamming support
\cite{chen2024lifting}.
Learned inference was also used to identify activity
or movement intention from sensor signals
\cite{yang2025lumbar,wang2025r41}.
The presence of a sensor was therefore distinguished
from its demonstrated use in selecting or controlling
the mechanical action.

Preset targets or operator-selected modes were
the most frequently documented command source,
followed by posture or motion
(Fig.~\ref{fig:device_family_overview}D).
A prescribed pressure target was maintained by
the pressure-adjustable scoliosis orthosis
\cite{lin2020}.
Estimated lumbar loading and preference-informed
calibration were used to determine pelvic tightening
in the Active Corset
\cite{yoshida2018corset}, while timed or randomized
commands were used to generate balance perturbations
\cite{yamamoto2023reactive}.
Intervention selection could therefore be based
on prescription, calibration, or an exercise schedule
without continuous movement-intention detection.

Once an action had been selected, threshold or phase
switching could determine its engagement, while
feedback control could regulate a specified output.
Force and position PID control were reported for
the adjustable-ring orthosis
\cite{gan2025r232}.
The measurement location also distinguished
otherwise similar control descriptions.
Internal actuator pressure was regulated in the
shoulder-cue device, whereas body-interface pressure
was monitored and regulated in the pressure-adjustable
orthosis
\cite{okuda2026,lin2020}.
Both are included under pressure feedback in
Fig.~\ref{fig:device_family_overview}E, but only
the latter directly concerns pressure at the body
interface. The controlled variable and its measurement
location are therefore needed to interpret what
a feedback loop establishes.

These classifications describe how an intended action
was selected or regulated. They do not establish that
the action reached the wearer or produced the intended
outcome.
Across the corpus, alignment, support during activity,
movement assistance, postural adjustment, and
balance-related needs were implemented through different
combinations of contact region, load path, mechanical
action, and engagement timing. Similar needs were
addressed through different actions, while the same
actuation technology served different functions. The
relevant design unit is therefore the relationship
between the postural need, intended function, body action,
and task, rather than the actuator category alone.
Whether these intended actions were delivered to the body
and linked to wearer outcomes is examined next.

\begin{figure*}[!t]
    \centering
    \includegraphics[width=\textwidth]
    {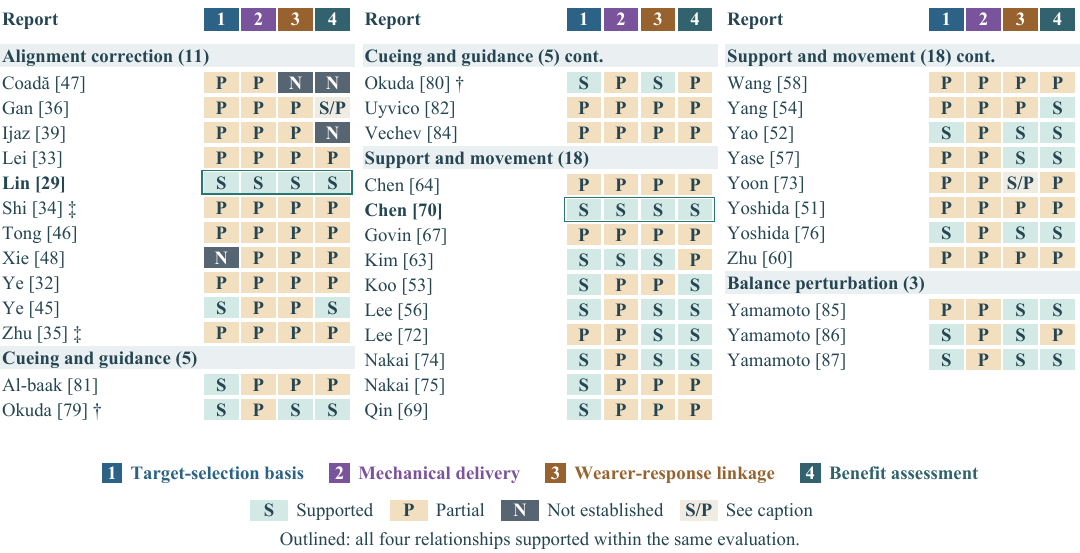}
    \caption{Evidence connections from intervention targets to wearer benefit across 37 report-specific configurations.
S/P: Gan~\cite{gan2025r232}, benefit S immediately/P at follow-up;
Yoon~\cite{yoon2023r9}, response linkage S for range of motion/P for lifting.
Yao ratings concern the complete suit~\cite{yao2019};
Yase benefit concerns acute muscular assistance~\cite{yase2021r250};
Kim delivery concerns external compression, with spinal-stability
benefit partial~\cite{kim2024r123}.
$\dagger$ Shared posture experiment; $\ddagger$ possible shared case.
Ratings indicate evidence coverage, not effectiveness. Record-level classifications and source-linked appraisal records
are provided in Supplementary Tables S40--S44, S52, and S54.}
    \label{fig:evidence_connections_matrix}
\end{figure*}

\section{From Intended Mechanical Action to Wearer Benefit}
\label{sec:mechanical_action_benefit}

This section addresses the second objective: whether the
mechanical action intended by each device was established
at the body and linked to the intended postural outcome.

The synthesis draws on 60 report-specific configuration
records spanning 47 device families. A configuration record
is the analytical unit associated with a specific report,
device version, and arrangement. It is not equivalent to an
independent study, participant sample, or experiment. Of these
records, 37 included an evaluation of an intended wearer
benefit, 19 provided design or technical evidence without
benefit evaluation, three examined operation or mechanisms,
and one had an unclear evaluation scope. Some configuration
records were derived from the same or overlapping experiments
reported in different publications. These records were retained
to preserve report-specific evidence links, but shared
experiments were flagged and were not treated as independent
evidence.

The 37 benefit-evaluating configuration records were assessed
for four connected relationships: the basis for selecting the
intervention, the mechanical action delivered to the body, the
linkage between that action and the wearer response, and the
assessment of the intended benefit
(Fig.~\ref{fig:evidence_connections_matrix}). Only three records
directly supported mechanical delivery, and only two supported
all four relationships. These counts describe evidence coverage
across configuration records. They do not represent counts of
independent experiments. Membership in this subset reflected
the evaluation's purpose, irrespective of its findings. Each
configuration record could include multiple evaluations, and
records from different reports could share an experiment.

\begin{figure*}[!t]
    \centering
    \includegraphics[width=\textwidth]
        {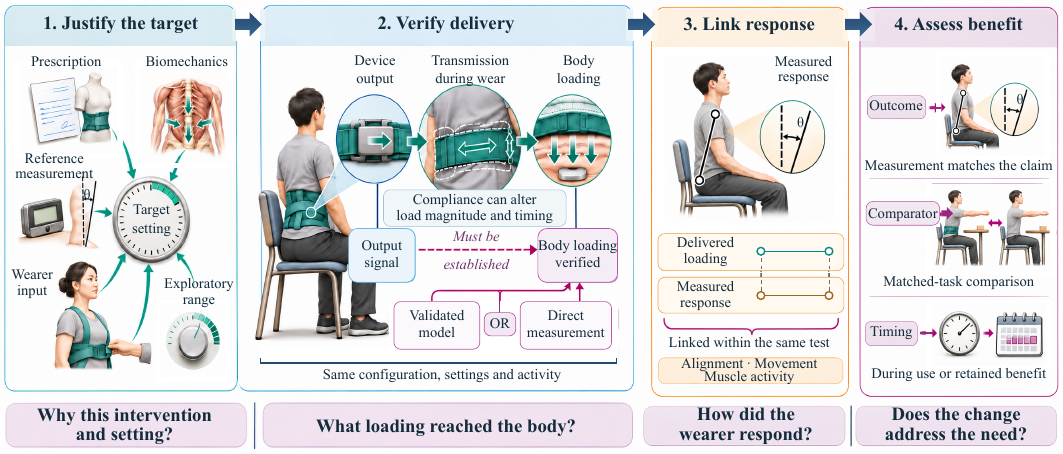}
    \caption{Evidence connections from intervention
    targets to wearer benefit. Target settings require
    a purpose-appropriate justification. Device output
    must be distinguished from loading delivered to the
    body, which can be altered by transmission through
    compliant structures. Direct measurements or
    validated models should represent the configuration,
    settings, and activity used in the benefit test.
    Measured wearer responses are interpreted against
    the intended claim using an appropriate outcome,
    comparator, and assessment timing. Illustrations
    are schematic; arrows indicate evidence connections,
    not proof of causation.}
    \label{fig:mechanical_evidence_pathway}
\end{figure*}

The following subsections examine these relationships in
sequence. Figure~\ref{fig:mechanical_evidence_pathway}
summarizes the evidence required to connect an intervention
setting to delivered action, wearer response, and intended
benefit.

\subsection{Selection of Intervention Targets}
\label{subsec:selection_intervention_targets}

Intervention targets were selected through clinical
prescription, biomechanical calculations, reference
measurements, wearer response or preference, and
exploratory ranges
\cite{lin2020,lee2022r234,albaak2026r25,
ye2026,yoshida2018corset,ali2022r148}.
These approaches provided a basis for choosing loading
magnitudes, locations, activation thresholds, or test
ranges. Selection was assessed against the stated
purpose, postural need, and intended device function.

\textit{Clinical prescription.}
Lin et al. regulated interface pressure around an
orthotist-prescribed level following brace fitting
\cite{lin2020}. The prescription defined the intended
target, while the 80--120\% band defined the allowable
control range rather than an absolute corrective pressure.

\textit{Biomechanical calculations.}
Physical-demand estimates informed assistance requirements.
SpiRo's 75~Nm maximum assistance target was derived from
a cited 150~Nm torso-lifting torque estimate and an
approximately 50\% age-related strength-loss rationale
\cite{lee2022r234}. Kim et al. constructed an
angle-dependent abdominal-pressure profile from published
relationships between lumbar movement, abdominal pressure,
and muscle activity~\cite{kim2024r123}. These calculations
made the design rationale explicit, although its
applicability depended on the underlying population
and task assumptions. Kim et al. identified optimization
of the pressure profile as further work.

\textit{Reference measurements.}
Recorded posture or capacity provided a basis for relative
settings. The dental posture belt used recordings from
five healthy dentists to define percentile-based
intervention thresholds~\cite{albaak2026r25}.
Nakai et al. measured maximum abdominal pressure and
tested settings at 40\% and 70\% of sex-specific group
means~\cite{nakai2025lifting}. These approaches defined
departures from observed posture or fractions of measured
capacity. A setting derived from a group reference,
however, was not equivalent to one scaled to the
individual wearer's measurements.

\textit{Wearer response and preference.}
Observed responses informed adjustment during fitting.
Ye et al. selected tolerable padding settings using
reduced peak seat pressure and balanced seated contact
area~\cite{ye2023r163}. Their later MRI-guided study
adjusted pressure while observing spinal alignment,
subject to pressure and acceptability limits
\cite{ye2026}. Selection therefore relied on a
seating-pressure proxy in one study and the targeted
alignment in the other. The Active Corset instead
used comfortable and secure settings from 44 participants
to derive a general tightening relationship
\cite{yoshida2018corset}. Individual differences were
not incorporated into that rule, showing that wearer
input could inform selection without producing an
individualized prescription.

\textit{Exploratory ranges.}
Some studies selected several settings to investigate
how mechanical or wearer responses varied. The active
soft-brace finite-element study justified a 0--20~N
band-force range through biomechanical and
literature-based considerations~\cite{ali2022r148}.
The shoulder-cue study compared stimulus levels,
with the journal report relating the posture-test
range to perceptual findings~\cite{okuda2026}.
These ranges supported investigation of responses
without establishing an optimal setting for an
individual wearer.

A design requirement, wearer-specific setting, and
exploratory range served different purposes and did
not require the same degree of individualization.
Each nevertheless required a traceable justification.
Calibration alone did not explain why an intervention
setting was appropriate. A justified setting therefore explains why an action was
selected, but does not establish what loading reached the
body or whether the intended postural outcome followed.

\subsection{\textcolor{subsectioncolor}{Verification of Mechanical Delivery}}
\label{subsec:verification_mechanical_delivery}
\leavevmode\normalcolor

Verifying mechanical delivery establishes what intervention
the wearer actually received. Commanded pressure, actuator
force, or stiffness may differ from the loading transmitted
through a soft wearable because garment stretch, attachment
compliance, fit, and movement alter its magnitude and timing
\cite{massardi2022interaction,khatavkar2025}. Actuator output was therefore treated as evidence of device
capability, whereas body-level loading was treated as
evidence of mechanical delivery.
Without delivery evidence, an unchanged outcome may reflect
insufficient loading or an ineffective assistance strategy.
An improvement likewise does not establish that the
intended mechanical action produced it. Delivery measurements
help distinguish these explanations and determine whether
compared settings produced different loading at the body.

Across the 37 benefit-evaluating configurations, mechanical
delivery was supported in three and partially supported
in 34 (Fig.~\ref{fig:evidence_connections_matrix}). Thus,
the reviewed evaluations generally provided some relevant
mechanical evidence, but rarely established the complete
body-level action under the same conditions used to assess
the intended benefit. 

Three evaluations illustrate distinct evidence connections.

\textit{Lin: delivery verified, clinical advantage unresolved.}
Lin et al. monitored interface pressure during a one-year
randomized comparison with conventional bracing
\cite{lin2020}. The adjustable orthosis maintained the
prescribed pressure range for longer, but did not produce a
statistically significant between-group advantage in Cobb
angle. The study therefore verified delivery of the prescribed
intervention without establishing superior clinical correction.

\textit{Chen: delivered force explained task dependence.}
Chen et al. compared defined stiffness settings with measured
force--angle behavior during standing and walking perturbations
\cite{chen2026r210}. Higher stiffness improved margin of stability during
standing, but no significant additional benefit was detected
during walking, where the force difference between settings
was smaller. Delivery
measurements therefore supplied a task-specific explanation
for the outcome pattern, although they did not establish a
causal mechanism or longer-term benefit.

\textit{Kim: compression verified, benefit evidence incomplete.}
Kim et al. checked a tension-derived compression estimate
against an abdominal interface sensor and recorded compression
during movement~\cite{kim2024r123}. This supported the
external compression delivered by the device, but acceleration
variability did not fully establish the claimed spinal-stability
benefit. The study thus shows that verified body-level action does not
by itself establish that the intended benefit was demonstrated.

Together, these cases show that an evaluation may verify
delivery without demonstrating superior benefit, explain
task-dependent outcomes without proving causation, or verify
body-level action while leaving the benefit measure incomplete.
Mechanical delivery is therefore one relationship in the
evidence chain, not evidence of effectiveness by itself.

The remaining delivery gaps arose for several reasons.

\textit{Component capacity was not connected to loading during wear.}
Actuator tensile force, rotational output, and locking
capacity established useful engineering capabilities
\cite{koo2025r211,yase2021r250,li2023origami}.
Additional evidence was needed to establish how those
outputs reached the wearer through the fitted device.
Khatavkar et al. illustrated this distinction by reporting
lower peak forces during lifting than during tensile
testing, attributed to body attachment and coupling
\cite{khatavkar2025}.

\textit{Operating settings did not fully characterize body action.}
The MRI-guided brace related internal pressure to alignment
images without measuring the spatial distribution of
corrective contact pressure~\cite{ye2026}.
The shoulder-cue device related stimulus pressure to
perception and trunk movement without measuring physical
skin-shear force~\cite{okuda2026}. These studies established
responses under specified settings while leaving part
of the relationship between those settings and body
loading unresolved.

\textit{Characterization did not fully represent the benefit test.}
Gan and Yoon measured contact force, interface pressure,
or transmission tension under specific test conditions,
but these measurements did not fully establish loading
during the corresponding benefit evaluations
\cite{gan2025r232,yoon2023r9}.
Vechev et al. used plastic strips in place of active
clutches to isolate fabric-layout effects
\cite{vechev2022}. That experiment informed transmission
design but did not fully establish delivery by the active
assembly used in task testing. Measurements or validated
models therefore needed to represent the configuration,
settings, and activity supporting the benefit claim.
Study-specific quantities and test contexts are detailed in Supplementary Tables S49--S50.

Mechanical delivery was the sole partially supported
relationship in six configuration records. Establishing
body-level loading during the evaluated task would address
the remaining evidence connection in those records.
Causal interpretation would still depend on the
comparison design.

\subsection{Wearer Outcomes and Evidence of Benefit}
\label{subsec:interpretation_wearer_outcomes}

The evaluations examined spinal alignment, muscular demand,
movement, postural adjustment, and balance. Across the
37 benefit-evaluating configurations, wearer-response
linkage was supported in 14, partially supported in 21,
and not established in one. One configuration received different ratings across its evaluation
records.
(Fig.~\ref{fig:evidence_connections_matrix}).
These judgments concerned whether responses were linked
to the tested intervention, irrespective of whether
findings were positive, null, or mixed. Benefit assessment
additionally required outcomes, comparisons, and timing
appropriate to the intended improvement.

\textit{Alignment changes and treatment benefit.}
The brace studies also show why immediate alignment
response and comparative treatment benefit should be
distinguished. Alignment changed during brace wear, but
the comparison between adjustable and conventional
bracing did not establish superior Cobb-angle correction
\cite{lin2020,ye2023r163,ye2026}.
Gan et al. also reported imaging improvements, although
their connection to the separately measured force
regulation remained unresolved~\cite{gan2025r232}.
An observed alignment change therefore did not by itself
establish that a particular control strategy improved
treatment.

\textit{Muscular demand, movement, and stability.}
Several studies reported lower muscle activity during
assistance, with effects varying across muscles and
movement phases
\cite{yao2019,zhu2023,kim2024r123,nakai2025lifting}.
Reduced activation supported a muscular-demand claim,
but did not by itself establish improved alignment,
movement coordination, or spinal stability.
In SpiRo, both twisted-string-actuator assistance alone
and the complete system reduced erector-spinae activity,
but their effects on lumbar motion relative to pelvic
motion differed~\cite{lee2022r234}. Measuring muscle
activity and movement together showed whether reduced
muscular demand coincided with the intended movement
pattern.

Interpretation also depended on how an outcome was
measured. Kim et al. directly recorded muscle activity
but inferred spinal stability from acceleration variability
\cite{kim2024r123}, making the muscular-demand assessment
more direct than the stability assessment.
The pneumatic-jamming study used movement measurements
to predict muscle activation and lumbar loading
\cite{chen2024lifting}. Such predictions can inform
quantities that are difficult to measure directly,
but their interpretation depends on model validity
\cite{hicks2015validation}.

\textit{Comparators and attribution of effects.}
Yang et al. compared active, inactive, and no-device
conditions, allowing activation to be examined separately
from wearing the device~\cite{yang2025lumbar}.
Yao's active-suit versus no-suit comparison assessed
the complete intervention without separating powered
assistance from passive support~\cite{yao2019}.
In Yoon et al., lifting instructions differed between
conditions, leaving the contribution of assistance
unresolved for that task. Response linkage was supported
for the separate range-of-motion evaluation
\cite{yoon2023r9}. The comparator therefore determined
whether a finding could be attributed to the complete
device or more specifically to its actuation.

\textit{Postural adjustment and retained learning.}
Wearers changed trunk angle in response to shoulder
cues~\cite{okuda2026}. The dental belt recorded returns
to a predefined posture range after alerts and pneumatic
correction, while the Selsyn backpack recorded fewer
slouch events over repeated use
\cite{albaak2026r25,uyvico2022r222}.
The latter systems combined prompting and mechanical
assistance, leaving their separate contributions unclear.
These observations documented adjustment during use
but did not establish whether it persisted after cues
or assistance were removed.

\textit{Balance assistance and training effects.}
Chen's perturbation assessments concerned immediate
stability while assistance was available
\cite{chen2026r210}. An abdominal-pressure belt improved
posterior-direction and composite reach performance,
with no detected anterior reach difference
\cite{nakai2023balance}. These findings supported
assessment of assisted performance without establishing
lasting balance improvement or reduced falls.

The perturbation-training studies instead examined
recovery after practice. Selected outcomes improved
within training groups, but those improvements did not
differ significantly from the sham groups
\cite{yamamoto2023reactive,yamamoto2024}.
The comparisons therefore did not establish an additional
training benefit, and delayed retention was not assessed.
Improvement while assistance was available and improvement
acquired through practice represented distinct benefits.

Taken together, the evidence more often established that
a device could be configured or that a wearer response
occurred than that the delivered body-level action produced
the intended postural outcome under a matched comparison.
The interpretation of benefit therefore depended on the
outcome measured, the comparator used, and the timing of
assessment. Whether an established or plausible benefit
justifies the demands of wearing and operating the device
is examined next through safety, comfort, usability, and
benefit--burden comparisons.

\begin{figure}[!t]
    \centering
    \includegraphics[width=\columnwidth]
    {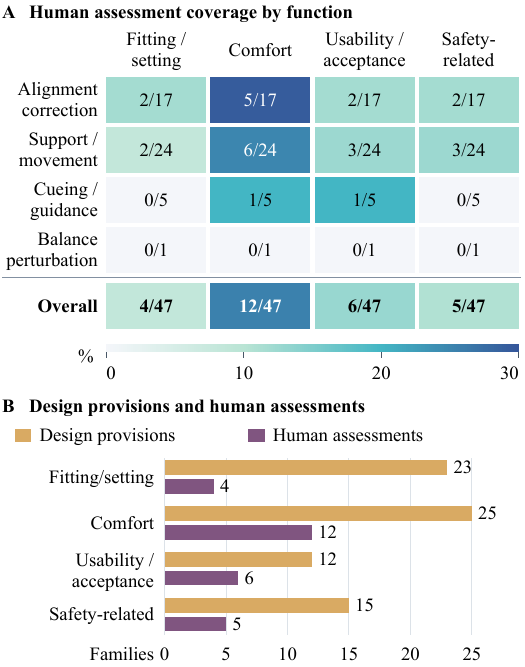}
    \caption{Human--robot interaction assessment coverage and design provisions across 47 device families. (A) Assessment coverage by principal intended function. Cells show assessed families/total families within each function; colour indicates the corresponding percentage. The overall row is descriptive. (B) Families with documented design provisions and human assessments in each domain, counted independently. Assessments do not necessarily evaluate the reported provision. Families may contribute to multiple domains. Coverage indicates reported assessment, not demonstrated comfort, usability, safety, or effectiveness. Underlying family-level counts are provided in Supplementary Tables S36--S39, with report-specific human-assessment records
in Supplementary Tables S36A and S38A.}
    \label{fig:hri_evidence_coverage}
\end{figure}

\section{Human Factors and Benefit--Burden Balance}
\label{sec:human_factors}

This section addresses the third objective: how safety,
comfort, and usability were evaluated, and whether benefits
and wearing burdens were compared under corresponding
conditions. For a soft trunk robot, these are properties of
the interaction between the device and its intended wearer,
task, and duration of use. They cannot be inferred from
mechanical performance alone
\cite{baltrusch2020perspectives,kermavnar2021back,benchmark}.

\begin{table*}[!t]
\centering
\caption{Intended benefits, observed findings and
documented wearing burdens by device function.}
\label{tab:benefit_burden_summary}
\footnotesize
\setlength{\tabcolsep}{4pt}
\renewcommand{\arraystretch}{1.08}

\begin{tabular}{@{}
    >{\raggedright\arraybackslash}p{.14\textwidth}
    >{\raggedright\arraybackslash}p{.18\textwidth}
    >{\raggedright\arraybackslash}p{.36\textwidth}
    >{\raggedright\arraybackslash}p{\dimexpr.32\textwidth-24pt\relax}
    @{}}
\toprule
\textbf{Function} &
\textbf{Intended benefit} &
\textbf{Observed benefit} &
\textbf{Documented burden} \\
\midrule

Alignment correction &
Improve spinal alignment or control deformity. &
Immediate Cobb-angle reductions
\cite{ye2023r163,ye2026}.
Pressure-adjustable bracing did not demonstrate
superior Cobb-angle outcomes over conventional
bracing at one year \cite{lin2020}. &
Pressure-related discomfort in one participant
\cite{ye2026}.
Pump noise requiring overnight suspension of
regulation, weekly charging, and appearance-related
withdrawal \cite{lin2020}. \\
\addlinespace[3pt]

Support and movement assistance &
Reduce physical demand while supporting posture
or movement. &
Lower muscle activity during selected tasks
\cite{yao2019,yoon2023r9}.
Adaptive tightening reduced estimated belt tension
without a detected difference in estimated spinal
compression \cite{yoshida2018corset}.
Perceived support and lower effort during slow
pool activities \cite{qin2026r205}. &
Attachment discomfort during formative testing
\cite{yao2019}.
High-tension discomfort during characterization
\cite{yoon2023r9}.
Belt-tightening demand, assessed as a mechanical
proxy \cite{yoshida2018corset}.
Activity-dependent movement constraints
\cite{qin2026r205}. \\
\addlinespace[3pt]

Cueing and guidance &
Prompt the wearer to adopt the intended posture. &
Small immediate trunk-pitch changes
\cite{okuda2025r26,okuda2026}.
Return to the defined postural zone in 43/47 events
in one participant \cite{albaak2026r25}. &
No adverse wearing burden established in these
evaluations; reference-posture interpretation
was reported as a usability issue
\cite{okuda2025r26,okuda2026,albaak2026r25}. \\
\addlinespace[3pt]

Balance perturbation &
Improve reactive balance through repeated
perturbation practice. &
Selected immediate post-training improvements;
the sham-controlled studies did not demonstrate
additional training benefit
\cite{yamamoto2019balance,yamamoto2023reactive,
yamamoto2024}. &
Wearer-burden assessment not identified in
the audited training reports
\cite{yamamoto2019balance,yamamoto2023reactive,
yamamoto2024}. \\

\bottomrule
\end{tabular}

\vspace{3pt}
\begin{minipage}{\textwidth}
\scriptsize
\textbf{Scope.}
Function-level synthesis; findings are study-specific
and are not pooled.
Matching citations identify findings from the same
reports, but benefit and burden may concern different
evaluation stages, as indicated.
``Observed benefit'' retains null and mixed findings.
Unreported burdens are not assumed absent.
The two Okuda reports share a posture experiment.
\end{minipage}
\end{table*}

\subsection{Human Evaluation of Safety, Comfort, and Usability}
\label{subsec:hri_practical_use}

Human-factor evidence connects the robot's intended function
to the conditions under which a wearer can use it. The relevant
chain is not simply whether a device contains a comfort or
safety feature. It is whether the requirement was defined,
implemented in the device, assessed with the intended wearer,
and interpreted under the task and assistance condition for
which the feature was provided
\cite{astmF3794fit2025,iso9241usability2018,
isoiecguide51safety2014}.

The corpus showed a consistent difference between provision
and demonstration. Across 47 device families, fitting or
adjustment provisions were reported in 23 families, but
fitting- or setting-related human assessments in four.
Comfort provisions occurred in 25 families and comfort
assessments in 12. Usability or acceptance provisions
occurred in 12 families and corresponding assessments in six.
Safety-related provisions occurred in 15 families, whereas
safety-related human assessments occurred in five
(Fig.~\ref{fig:hri_evidence_coverage}). These counts show
where human requirements entered device design and where
studies examined whether the resulting interaction worked
for the wearer. The underlying counts and contributing records are documented in
Supplementary Tables S36--S39.

The evidence differed in the decision it could support.
Material testing of a nighttime brace measured air
permeability, stretch, recovery, and surface properties for
material selection
\cite{lei2024r220}. In contrast, the MRI-guided brace
increased pressure while recording acceptability during the
same loading sequence; one participant described 14~kPa as
uncomfortable but acceptable
\cite{ye2026}. The first type of evidence informs material
choice, while the second relates a wearer response to a
specific loading condition. A post-session garment rating of
$5.88\pm1.20$ for comfort described the overall wearing
experience, but did not identify which pressure, attachment,
or assistance condition produced that experience
\cite{koo2025r211}.

Adjustment evidence illustrates the difference between
technical capability and successful operation. Four families
provided fitting- or setting-related human evidence through
tolerance-informed fitting, pressure or alignment adjustment,
preference-informed tightening, or accommodation of body size
\cite{ye2023r163,ye2026,yoshida2018corset,
qin2026r205}. These assessments show that settings were
adapted to the wearer, but they address different questions
from independent donning, adjustment, and removal. The
static-sway exosuit additionally reported an average donning
time below 180~s, providing an operational measure of
preparation demand
\cite{lee2025r3}. Usability therefore becomes interpretable
when the study specifies the operation the wearer must perform
and the condition in which it must be completed.

The same principle applies to cueing and protective
functions. In the shoulder skin-deformation studies,
participants did not always associate the displayed neutral
posture with the posture they felt was straight
\cite{okuda2025r26,okuda2026}. This finding identifies a
reference-posture and cue-interpretation problem rather than
a general usability score. The Dental Smart Belt incorporated
a pressure-relief valve and an on/off control
\cite{albaak2026r25}; these features define intended
safeguards, whereas testing their release, accessibility, and
use under exposure would establish how those safeguards
operate. Perceived-safety ratings, stopping criteria, and
operational-event reports provide related but different
evidence channels
\cite{ye2026,koo2025r211,albaak2026r25}.

Continued use adds an exposure dimension that short
comfort assessments cannot capture. In the pressure-adjustable orthosis trial, pump noise
led to suspension of night-time regulation, weekly
charging was required, and one participant withdrew
because of bulky appearance~\cite{lin2020}. These
observations show that total exposure depended on
operational and practical demands in addition to local
contact tolerance. They
also distinguish local comfort, active regulation, total wear
time, and willingness to continue as separate outcomes rather
than treating them as interchangeable indicators of
acceptance.

Across the corpus, the most actionable human assessments were
those that linked an observation to a changeable condition:
pressure acceptability informed loading selection, attachment
discomfort informed interface redesign, donning time identified
an operating demand, and cue interpretation informed reference-
posture calibration
\cite{ye2026,yao2019,lee2025r3,okuda2026}. 

These findings complete the human-evaluation part of Objective 3
and motivate the benefit--burden analysis that follows.

\subsection{Benefit--Burden Balance}
\label{subsec:benefit_burden}

Benefit--burden balance asks whether the improvement obtained
from the robot is worthwhile under the demands required to
obtain it. The relevant alternative depends on the claim and
may be no garment, inactive wear, conventional support, or a
simpler intervention. An advantage over no assistance does
not by itself establish an advantage over the alternative
that would otherwise be used
\cite{medrano2023economic,kermavnar2021back,benchmark}.

Three levels of evidence should be distinguished. An effect
shows what changed. Correspondence shows whether the benefit
and burden concerned the same participants, configuration,
assistance setting, task, and exposure. Value shows how that
combination should be judged for the intended user, task, and
alternative. A numerical net-benefit score is not required
for correspondence; it requires that favorable and unwanted
effects are interpreted under conditions that belong to the
same comparison. A preference, clinical requirement, or
occupational criterion is then needed to explain why one
trade-off is worthwhile
\cite{tervonen2023benefitrisk,ingraham2023preference}.

Fourteen of the 37 benefit-evaluating configuration records
contained broad burden, tolerance, or acceptance evidence.
This is not a count of 14 matched benefit--burden comparisons.
Four records provided illustrative condition-linked approaches,
three provided session-level experience evidence, and seven
provided formative, fitting-stage, post-session, or otherwise
limited correspondence. A corresponding burden assessment
was not established for the remaining 23 records
(Table~\ref{tab:benefit_burden_summary}; Supplementary Tables
S45--S48). The central gap was
therefore correspondence between the condition producing the
benefit and the condition in which the burden was assessed.

The MRI-guided brace supplied setting-linked evidence by
observing alignment while pressure acceptability was assessed
during the same loading sequence
\cite{ye2026}. The Active Corset supplied a mechanical
comparison: adaptive and constant tightening were compared
during the same task using estimated lumbar compression and
belt tension, which were combined in a tightening-load index
\cite{yoshida2018corset}. The first study related an immediate
postural response to tolerable loading; the second quantified
a mechanical demand associated with two control strategies.
Together they show how correspondence can be established at
the setting or task level, while also showing that a mechanical
burden proxy does not replace experienced discomfort or
acceptance.

The aquatic wearable study supplied matched qualitative
evidence. Three participants wearing pregnancy simulators
performed pool activities with and without the device, while
interviews and observations examined support, effort, and
movement constraints in the same activities
\cite{qin2026r205}. This connected favorable and unwanted
effects within the use context and identified where the
device was useful, particularly for slower relaxation-oriented
activity. Its contribution was an interpretation of practical
value during prototype use rather than a numerical valuation,
and the simulated population defined the scope of that
interpretation.

The pressure-adjustable orthosis also supplied longitudinal
evidence linking the delivered intervention to routine use.
Pump noise, charging requirements, regulation interruptions,
total wearing time, and withdrawal because of bulky appearance
were recorded during treatment~\cite{lin2020}. These
observations show how operational demands shaped exposure and
why pressure delivery, local comfort, continued use, and
treatment benefit should be interpreted separately.

The intended benefit also determined the required assessment
timing. Assistance during a task should be assessed while the
robot is operating under representative conditions. Training
for independent postural control requires assessment after
assistance and corrective feedback have been withdrawn.
The reviewed balance-training studies reported immediate or
post-training changes, but sham-controlled comparisons did not
establish an additional training benefit, and delayed retention
or transfer was not established
\cite{yamamoto2019balance,yamamoto2023reactive,
yamamoto2024,yoshida2025r133}. Immediate performance while
the robot is worn and independent improvement after practice
therefore represent different benefits and require different
comparisons.

The answer to the third objective is twofold. Safety, comfort,
and usability were evaluated through fitting and tolerance
checks, session-level ratings, operational observations,
protective-function testing, perceived-safety reports, and
longitudinal records. These assessments were valuable when
they identified a setting, interface, operation, or exposure
condition that could be changed. Benefit--burden evidence was
strongest when the benefit and burden were measured in the same
activity, assistance condition, or treatment period. The
corpus therefore provides several concrete trade-offs, but a
smaller set of comparisons that support a decision about value
in use. A complete judgment requires the intended user, task,
alternative, exposure period, and criterion for an acceptable
trade-off to be specified together
\cite{baltrusch2020perspectives,tervonen2023benefitrisk}.

\begin{figure*}[!t]
  \centering
  \includegraphics[width=\textwidth]{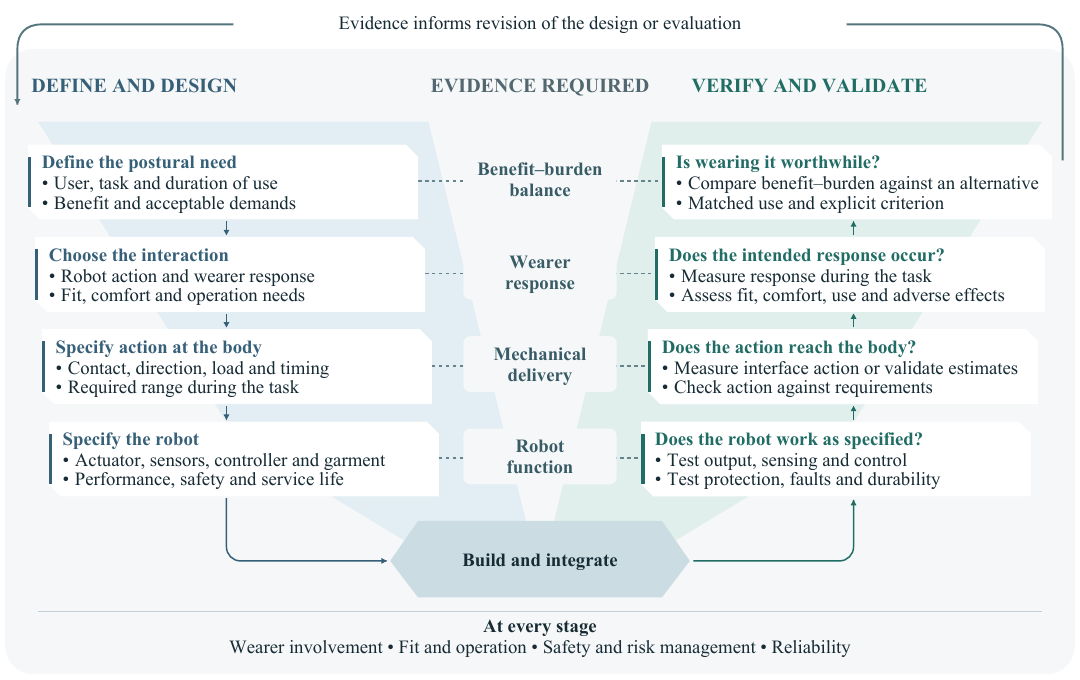}
  \caption{TRACE, Trunk Robot Assessment and Connected Engineering.
  Each dashed link pairs a design decision with its evaluation.
  The sequence runs down the design column and up the evaluation
  column, with revision possible at any level. The structure
  combines needs-led development~\cite{davila2019mosar}, connected
  component and system evaluation~\cite{lopreti2026benchmarking},
  wearer-requirement assessment~\cite{frances2020requirements},
  and requirements traceability~\cite{nasa2017systems}.
  Continuing requirements are tailored to the intended use.
  Arrows indicate development logic rather than a fixed testing
  sequence.}
  \label{fig:design_evidence_cycle}
\end{figure*}

\section{TRACE: Connecting Design Decisions to Wearer Evidence}
\label{subsec:discussion_design_evidence}

The review identified a structural problem in the evaluation of
trunk wearable robots. First, postural needs were often described
without specifying the mechanical action intended to address them
(Table~\ref{tab:device_inventory}). Second, intervention settings
and actuator outputs were not consistently verified as forces,
pressures, moments, or movements delivered at the body interface
(Table~\ref{tab:benefit_burden_summary}). Third, postural
outcomes were frequently assessed separately from safety, comfort,
usability, and wearing exposure
(Fig.~\ref{fig:hri_evidence_coverage},
Section~\ref{subsec:benefit_burden}). 
These breaks make it difficult
to determine whether a device produced the intended body-level
action, whether that action produced the claimed postural response,
and whether the response justified the demands of use.

Established development and evaluation approaches provide
complementary foundations for addressing these problems.
Needs-led wearable design connects user requirements to development
and evaluation~\cite{davila2019mosar,frances2020requirements}.
Design-for-benchmarking connects component tests with
integrated-system assessment~\cite{lopreti2026benchmarking}, while
requirements traceability preserves the rationale, verification
method, and result associated with each specification
\cite{nasa2017systems}. Benefit--risk methods further distinguish
the measurement of outcomes from the preferences or criteria used
to judge their value~\cite{tervonen2023benefitrisk}. Taken together,
these approaches provide the necessary ingredients, but they do not
organize the specific evidence chain required for trunk robots:
postural need, intended body action, delivered action, postural
response, wearing demands, and the resulting design decision.

TRACE, \emph{Trunk Robot Assessment and Connected Engineering}, is
proposed as an integration framework for this chain
(Fig.~\ref{fig:design_evidence_cycle}). Its contribution lies in
connecting established design and evaluation practices around the
relationships identified in this review. TRACE has two governing
requirements. First, each design decision is paired with an
evidence task that verifies the intended mechanical action,
assesses the resulting postural response, or characterizes the
demands imposed on the wearer. Second, these evidence streams are
interpreted together only when they refer to corresponding
participants, device configurations, tasks, exposure periods, and
comparators.

Figure~\ref{fig:design_evidence_cycle} presents TRACE as two
linked columns. The design column moves from defining the postural
need to specifying the body action and robot requirements. The
evidence column verifies robot function, confirms the action
delivered at the body, assesses the intended wearer response, and
judges whether the resulting benefit justifies the demands of use.
The dashed links identify the evidence corresponding to each design
decision, while the outer arrows indicate that evidence can revise
the design or the evaluation at any stage. TRACE is a traceability record for
linking a design claim to its verification and wearer evidence. It is not a 
quality score, a risk-of-bias instrument, or a validated maturity scale.

For each linked step, the study record should retain the
requirement and rationale, device configuration, comparator, task
and exposure, measurement criterion, result, and resulting design
action~\cite{nasa2017systems}. Corresponding evidence should refer
to the same relevant use condition, including the participant,
configuration, task, exposure period, and comparator. This
correspondence allows the investigator to relate the action
delivered by the robot to the postural response and to the safety,
comfort, usability, and exposure demands associated with obtaining
that response~\cite{tervonen2023benefitrisk}. Wearer involvement,
fit and operation, safety and risk management, and reliability
therefore remain continuing requirements throughout the
design--evaluation cycle~\cite{iso14971_2019,iec60300_2024}.

\emph{Worked example: pressure-adjustable orthosis.}
The intelligent pressure-adjustable orthosis illustrates how TRACE
can be applied from clinical need to design revision. The postural
need was to maintain corrective loading for adolescents with
idiopathic scoliosis. The design decision was to regulate the
orthosis pressure within an allowable range during treatment, with
conventional bracing providing the clinical comparator
\cite{lin2020}. The corresponding body-level requirement was that
the prescribed corrective pressure should reach the intended
contact regions and remain available for the intended wearing
period.

The trial illustrates how TRACE converts findings into a
specific design decision. The orthosis maintained the prescribed
pressure range for longer than conventional bracing, but it did
not produce a statistically significant between-group advantage
in Cobb angle~\cite{lin2020}. The pressure-regulation function
would therefore be retained as a verified delivery capability,
while superior clinical correction would not yet be claimed.

The next revision would address two linked questions. First,
pump noise, bulk, charging requirements, and treatment
interruptions should be reduced because they limited or
threatened the exposure needed to obtain the intended benefit.
Second, the prescribed pressure target and achieved exposure
should be reassessed against the alignment rationale. The next
evaluation should measure interface pressure, actual wearing
time, interruptions, burden, and Cobb angle under the same
clinical comparator~\cite{lin2020}. If exposure improves without
an improvement in alignment, TRACE would direct revision of the
loading rationale or clinical endpoint rather than further
refinement of pressure regulation alone.

The human-factors findings complete the Lin record. Comfort,
appearance, pump noise, charging requirements, actual wearing time,
interruptions, and discontinuation must be interpreted alongside pressure
exposure and Cobb-angle outcomes. In the trial, night-time regulation was
disabled because of pump noise, weekly charging was required, and one
participant withdrew because of bulky appearance~\cite{lin2020}. These
observations distinguish local contact tolerance from operational burden
and from the exposure actually achieved by the wearer.

The Lin case therefore shows how TRACE can be applied retrospectively:
verified pressure delivery is separated from unproven clinical
superiority, while wearing demands are considered when selecting the
next design change. The following example applies the same logic
prospectively to a development-stage device.

\emph{Prospective worked example: TANDEM Second Spine.}
TANDEM's ``Second Spine'' provides the prospective counterpart to the
Lin case. It is a development-stage, tensegrity structure
intended to support the trunk during lifting while preserving movement
\cite{tandempatent}.

A TRACE evaluation would prespecify the intended user group, lifting
task, load, exposure, device configuration, and no-exosuit comparator.
Cable tension, forces at the shoulder, waist, and thigh attachments, and
trunk kinematics would be measured synchronously and combined with the
device geometry to estimate the net moment delivered to the trunk
\cite{massardi2022interaction,inYandell}. For a load-reduction claim,
the primary outcome would be a validated estimate of lumbar extensor
demand or spinal loading, compared with the no-exosuit condition. The
delivery criterion would be defined in advance from the design model,
including the expected direction and acceptable range of the trunk
moment during the relevant lifting phases. Trunk range of motion and
task performance would serve as movement-preservation criteria, while
fit, comfort, and movement restriction would be recorded under the same
protocol
\cite{torricelli2020benchmarking,benchmark,baltrusch2020perspectives}.

Failure to meet the delivery criterion would prompt revision of the
load path or attachment geometry. Delivery without the intended
loading benefit would prompt revision of the structural rationale or
benefit claim. Benefit obtained with unacceptable restriction or
discomfort would prompt revision of the harness and fit. Each resulting
revision would be recorded with its requirement, criterion, and test
result \cite{nasa2017systems}.

Together, the examples show that TRACE is intended both to interpret
completed evaluations and to plan evidence for devices that have not yet
been adequately tested. Safety, reliability, and service-life
requirements can be carried through the same record rather than treated
as separate end-stage checks. Protective functions should be specified
and evaluated through risk-management procedures
\cite{iso14971_2019}; repeated operation, maintenance, and
degradation should be linked to dependability assessments
\cite{iec60300_2024,iso15288_2023}. The practical contribution of
TRACE is to retain these requirements alongside the evidence
needed to judge postural value in use. It provides a common record
for deciding what the robot should do, what reached the body, what
changed in posture, what the wearer had to tolerate, and which
design decision follows from the combined result.

\section{Limitations}
\label{subsec:discussion_limitations}

This review has several limitations. The search was restricted to
five databases and English-language original reports with sufficient detail; 14 of the 60
included reports were identified through citation and hand
searching, indicating that supplementary searching contributed
eligible evidence. Screening disagreements required consensus
(inter-reviewer agreement before reconciliation:
$\kappa=0.331$), and extraction, device-family grouping, and
relationship coding involved interpretive judgments.

No formal risk-of-bias tool was applied. The relationship ratings
therefore describe reported evidence connections rather than
certainty of benefit or study quality. Heterogeneity in
populations, tasks, comparators, exposure periods, and outcomes
prevented quantitative pooling, while related reports and shared
experiments limited the independence of some records. Report,
configuration, and device-family counts represent different
analytical units and should not be interpreted interchangeably.
The reproducibility and usefulness of the review-specific
classification framework require prospective evaluation.

\section{Future Research Directions}
\label{sec:future_directions}

The review indicates that progress in trunk wearable robotics now
depends on moving from isolated demonstrations of device capability
to evidence of sustained value in use. Three priorities follow from
the identified gaps: establishing evidence maturity across the full
design--evaluation chain, personalizing assistance across users and
tasks, and determining whether benefit persists under real wearing
demands.

First, device maturity should be assessed across the complete
TRACE chain. Studies should specify the postural need and intended
body action, verify delivery at the body interface, assess the
claim-specific postural outcome, and measure the safety, comfort,
usability, and exposure conditions under which it was obtained
\cite{nasa2017systems,lopreti2026benchmarking}. Maturity should be
reported as an evidence profile that identifies the limiting link,
rather than as a single aggregate score.

Second, assistance should be personalized across users and tasks
while preserving the relationship between intervention setting,
delivered body action, and postural response. Adaptive strategies
should be compared with fixed and simpler controls on independent
tasks, using delivery accuracy, postural effectiveness,
recalibration, and wearing burden as outcomes
\cite{kim2024r123,chen2024lifting,hicks2015validation}.

Third, longitudinal studies should establish whether benefit
persists under real exposure and wearing conditions. Delivered
assistance, task exposure, postural outcomes, comfort, safety
events, interruptions, adherence, and device version should be
recorded together so that successive design changes can be
evaluated~\cite{lin2020,iec60300_2024}. Benefit--burden judgments
should use an explicit criterion or elicited preference rather than
a single physiological or comfort measure
\cite{tervonen2023benefitrisk}.
These research priorities are summarized in the Outstanding Questions box.

\par\medskip
\noindent
\begingroup
\setlength{\fboxsep}{8pt}
\setlength{\fboxrule}{0.5pt}
\fbox{%
\begin{minipage}{%
\dimexpr\linewidth-2\fboxsep-2\fboxrule\relax}
\small
\textbf{Outstanding Questions}

\begin{itemize}
\setlength{\itemsep}{0.6em}
\setlength{\parskip}{0pt}

\item How should evidence maturity be profiled across design,
delivery, wearer response, and use?

\item Which personalization strategies preserve effective
delivery and acceptable burden across users and tasks?

\item Which longitudinal measures establish sustained value in use
when exposure, adherence, safety, and device versions change?

\end{itemize}
\end{minipage}%
}
\endgroup
\par\medskip

\section{Conclusion and Outlook}
\label{sec:conclusion}

This review shows that soft wearable robots address trunk
postural needs through distinct robot--wearer interactions.
Corrective loading, task-dependent support, sensory cueing,
movement assistance, and balance perturbation assign different
mechanical roles to the robot and different responsibilities
to the wearer. These differences determine what should be
measured and when it should be measured.

Across 60 reports representing 47 device families, the evidence
was strongest for describing device capability and immediate
wearer response, but weaker for connecting the intended action
to the action delivered at the body and to the intended
postural outcome. Mechanical delivery was directly supported
in only three of 37 benefit-evaluating configurations and was
partially supported in the remaining 34. Human-factor
provisions were reported more often than assessments with
wearers, and benefit--burden evidence was most informative
when benefit and wearing demands were measured under the same
task, assistance condition, or treatment period.

The central contribution of this review is TRACE, which links
postural need, intended body action, robot requirements,
body-interface verification, wearer response, human
interaction, and benefit--burden judgment within one
design--evaluation record. TRACE converts an observed evidence
gap into a practical decision process: identify what the robot
should do, verify what reached the wearer, assess the
claim-specific response, and determine whether the result
justifies the demands of use.

The evaluation of trunk wearable robots should therefore move
beyond demonstrations of actuation or isolated posture change.
A convincing assessment must show what assistance reached the
intended wearer, what changed under the intended conditions of
use, and whether that change was sufficient to justify wearing
the device.

\section*{Acknowledgment}
ChatGPT (GPT-6 Astra, OpenAI) was used as a computational assistant for deduplication, record counts, tabulation, brainstorming for coding and figure scripts, figure generation and language editing.

\bibliographystyle{IEEEtran}
\bibliography{References}

@IEEEtranBSTCTL{RBMEFormattingControl,
  CTLuse_forced_etal = "yes",
  CTLmax_names_forced_etal = "2",
  CTLnames_show_etal = "1",
  CTLdash_repeated_names = "no"
}

@article{compression,
  author = {Golgouneh, Alireza and Dunne, Lucy E.},
  title = {A Review in On-Body Compression Using Soft Actuators and Sensors: Applications, Mechanisms, and Challenges},
  journal = {IEEE Reviews in Biomedical Engineering},
  volume = {17},
  pages = {166--179},
  year = {2024},
  doi = {10.1109/RBME.2022.3220505},
  url = {https://doi.org/10.1109/RBME.2022.3220505}
}

@article{back,
  author = {Ali, Athar and Fontanari, Vigilio and Schmoelz, Werner and Agrawal, Sunil K.},
  title = {Systematic Review of Back-Support Exoskeletons and Soft Robotic Suits},
  journal = {Frontiers in Bioengineering and Biotechnology},
  volume = {9},
  year = {2021},
  note = {Art. no. 765257},
  doi = {10.3389/fbioe.2021.765257},
  url = {https://doi.org/10.3389/fbioe.2021.765257}
}

@article{benchmark,
  author = {De Bock, Sander and Ghillebert, Jo and Govaerts, Ren{\'e}e and Tassignon, Bruno and Rodriguez-Guerrero, Carlos and Crea, Simona and Veneman, Jan and Geeroms, Joost and Meeusen, Romain and De Pauw, Kevin},
  title = {Benchmarking occupational exoskeletons: An evidence mapping systematic review},
  journal = {Applied Ergonomics},
  volume = {98},
  year = {2022},
  note = {Art. no. 103582},
  doi = {10.1016/j.apergo.2021.103582},
  url = {https://doi.org/10.1016/j.apergo.2021.103582}
}

@incollection{jbi,
  author = {Peters, Micah D. J. and Godfrey, Christina and McInerney, Patricia and Munn, Zachary and Tricco, Andrea C. and Khalil, Hanan},
  title = {Scoping Reviews},
  editor = {Aromataris, E. and Lockwood, C. and Porritt, K. and Pilla, B. and Jordan, Z.},
  booktitle = {{JBI} Manual for Evidence Synthesis},
  chapter = {10},
  publisher = {JBI},
  year = {2024},
  doi = {10.46658/JBIMES-24-09},
  url = {https://doi.org/10.46658/JBIMES-24-09}
}

@article{prisma,
  author = {Tricco, Andrea C. and Lillie, Erin and Zarin, Wasifa and O'Brien, Kelly K. and Colquhoun, Heather and Levac, Danielle and Moher, David and Peters, Micah D. J. and Horsley, Tanya and Weeks, Laura and Hempel, Susanne and Akl, Elie A. and Chang, Christine and McGowan, Jessie and Stewart, Lesley and Hartling, Lisa and Aldcroft, Adrian and Wilson, Michael G. and Garritty, Chantelle and Lewin, Simon and Godfrey, Christina M. and Macdonald, Marilyn T. and Langlois, Etienne V. and Soares-Weiser, Karla and Moriarty, Jo and Clifford, Tammy and Tun{\c{c}}alp, {\"O}zge and Straus, Sharon E.},
  title = {{PRISMA} Extension for Scoping Reviews ({PRISMA-ScR}): Checklist and Explanation},
  journal = {Annals of Internal Medicine},
  volume = {169},
  number = {7},
  pages = {467--473},
  year = {2018},
  doi = {10.7326/M18-0850},
  url = {https://doi.org/10.7326/M18-0850}
}

@article{quinonesyumbla2023,
  author = {Quinones Yumbla, Emiliano and Li, Dongting and Nibi, Tolemy M. and Aukes, Daniel M. and Zhang, Wenlong},
  title = {A Kinematically Constrained {Kalman} Filter for Sensor Fusion in a Wearable Origami Robot},
  journal = {ASME Letters in Dynamic Systems and Control},
  volume = {3},
  number = {1},
  year = {2023},
  note = {Art. no. 011005},
  doi = {10.1115/1.4056986},
  url = {https://doi.org/10.1115/1.4056986}
}

@inproceedings{bansode2017,
  author = {Bansode, Subodh and Shinde, Tanmay and Nimmagadda, Mahathi and Garapati, Satyanarayana and Abdel-Qader, I.},
  title = {Design and implementation of regulated-pressure brace with on-board control and monitoring abilities for the treatment of scoliosis},
  booktitle = {Proc. 2nd Int. Conf. Elect., Comput. Commun. Technol. (ICECCT)},
  pages = {1--5},
  publisher = {IEEE},
  address = {Coimbatore, India},
  year = {2017},
  doi = {10.1109/ICECCT.2017.8117983},
  url = {https://doi.org/10.1109/ICECCT.2017.8117983}
}

@article{yamamoto2024,
  author = {Yamamoto, Masataka and Shimatani, Koji and Hahn, Michael E. and Takemura, Hiroshi},
  title = {Immediate Effect of Wearable Balance Training Device on Muscle Co-Contraction and Postural Control During Standing},
  journal = {IEEE Transactions on Neural Systems and Rehabilitation Engineering},
  volume = {32},
  pages = {2230--2238},
  year = {2024},
  doi = {10.1109/TNSRE.2024.3412686},
  url = {https://doi.org/10.1109/TNSRE.2024.3412686}
}

@article{khatavkar2025,
  author = {Khatavkar, Rohan and Nguyen, The Bach and Chen, Yuanhao and Lee, Hyunglae and Sun, Jiefeng},
  title = {A Hybrid Variable-Stiffness Soft Back Support Device},
  journal = {IEEE Robotics and Automation Letters},
  volume = {10},
  number = {4},
  pages = {3238--3245},
  year = {2025},
  doi = {10.1109/LRA.2025.3541459},
  url = {https://doi.org/10.1109/LRA.2025.3541459}
}

@article{ye2026,
  author = {Ye, Zhongping and Wang, Zhen and Lei, Qiwen and Ma, Jingyi and Tong, Shuk-Fan and Zhang, Jun and Wei, Yanzhe and Shen, Xinping and Cheung, Kenneth Man-Chee and Yip, Joanne and Tong, Raymond Kai-Yu},
  title = {A Feasibility Study of an {MRI}-Guided Flexible Spinal Bracing System for Short-Term Scoliosis Correction},
  journal = {IEEE Transactions on Neural Systems and Rehabilitation Engineering},
  volume = {34},
  pages = {4460--4469},
  year = {2026},
  doi = {10.1109/TNSRE.2026.3748612},
  url = {https://doi.org/10.1109/TNSRE.2026.3748612}
}

@inproceedings{yao2019,
  author = {Yao, Zhejun and Linnenberg, Christine and Weidner, Robert and Wulfsberg, Jens Peter},
  title = {Development of a Soft Power Suit for Lower Back Assistance},
  booktitle = {Proc. Int. Conf. Robot. Autom. (ICRA)},
  pages = {5103--5109},
  publisher = {IEEE},
  year = {2019},
  doi = {10.1109/ICRA.2019.8794026},
  url = {https://doi.org/10.1109/ICRA.2019.8794026}
}

@article{lin2020,
  author = {Lin, Yangmin and Lou, Edmond and Lam, Tsz Ping and Cheng, Jack Chun-Yiu and Sin, Sai Wing and Kwok, Wing Kwan and Wong, Man Sang},
  title = {The Intelligent Automated Pressure-Adjustable Orthosis for Patients With Adolescent Idiopathic Scoliosis: A Bi-Center Randomized Controlled Trial},
  journal = {Spine},
  volume = {45},
  number = {20},
  pages = {1395--1402},
  year = {2020},
  doi = {10.1097/BRS.0000000000003559},
  url = {https://doi.org/10.1097/BRS.0000000000003559}
}

@article{okuda2026,
  author = {Okuda, Kohei and Nakamura, Takuto and Kuzuoka, Hideaki and Yamakoshi, Kohei and Suzuki, Yusuke},
  title = {A Wearable Shoulder Skin-Deformation Device Generating Illusory Forces for Posture Correction},
  journal = {IEEE Transactions on Haptics},
  volume = {19},
  number = {3},
  pages = {543--553},
  year = {2026},
  doi = {10.1109/TOH.2026.3686631},
  url = {https://doi.org/10.1109/TOH.2026.3686631}
}

@article{ijaz2023,
  author = {Ijaz, Malik Kishwat and Shomenov, Kemel and Otegen, Darkhan and Shehab, Essam and Ali, Md Hazrat},
  title = {Design and development of a {3D} printed water driven spinal posture corrector},
  journal = {The International Journal of Advanced Manufacturing Technology},
  volume = {124},
  number = {5-6},
  pages = {1457--1471},
  year = {2023},
  doi = {10.1007/s00170-022-10611-7},
  url = {https://doi.org/10.1007/s00170-022-10611-7}
}

@inproceedings{chen2024lifting,
  author = {Chen, Yu and Wang, Minda and Wang, Yifan},
  title = {Pneumatic Back Exoskeleton for Lifting Posture Detection and Correction},
  booktitle = {Proc. IEEE Int. Conf. Robot. Autom. (ICRA)},
  pages = {17494--17500},
  publisher = {IEEE},
  year = {2024},
  doi = {10.1109/ICRA57147.2024.10611702},
  url = {https://doi.org/10.1109/ICRA57147.2024.10611702}
}

@article{li2023origami,
  author = {Dongting Li and Emiliano Quinones Yumbla and Alyssa Olivas and Thomas Sugar and Heni Ben Amor and Hyunglae Lee and Wenlong Zhang and Daniel M. Aukes},
  title = {Origami-Inspired Wearable Robot for Trunk Support},
  journal = {IEEE/ASME Transactions on Mechatronics},
  volume = {28},
  number = {3},
  pages = {1466--1476},
  year = {2023},
  doi = {10.1109/TMECH.2022.3220136},
  url = {https://doi.org/10.1109/TMECH.2022.3220136}
}

@article{lee2025clutch,
  author = {Garam Lee and Eunho Sung and Joowan Kim and Jaeheung Park and Keewon Kim},
  title = {Development of Neutral Zone-based Lumbar Support Wearable Robot Utilizing an Electroadhesive Clutch},
  journal = {International Journal of Control, Automation and Systems},
  volume = {23},
  number = {2},
  pages = {370--381},
  year = {2025},
  doi = {10.1007/s12555-024-0518-8},
  url = {https://doi.org/10.1007/s12555-024-0518-8}
}

@inproceedings{vechev2022,
  author = {Velko Vechev and Ronan Hinchet and Stelian Coros and Bernhard Thomaszewski and Otmar Hilliges},
  title = {Computational Design of Active Kinesthetic Garments},
  booktitle = {Proc. 35th Annu. ACM Symp. User Interface Softw. Technol. (UIST)},
  pages = {1--11},
  publisher = {ACM},
  year = {2022},
  note = {Art. no. 23},
  doi = {10.1145/3526113.3545674},
  url = {https://doi.org/10.1145/3526113.3545674}
}

@article{zhu2023,
  author = {Kefan Zhu and Phuoc Thien Phan and Bibhu Sharma and James Davies and Mai Thanh Thai and Trung Thien Hoang and Chi Cong Nguyen and Adrienne Ji and Emanuele Nicotra and Hung Manh La and Tat Thang Vo-Doan and Hoang-Phuong Phan and Nigel H. Lovell and Thanh Nho Do},
  title = {A Smart, Textile-Driven, Soft Exosuit for Spinal Assistance},
  journal = {Sensors},
  volume = {23},
  number = {19},
  year = {2023},
  note = {Art. no. 8329},
  doi = {10.3390/s23198329},
  url = {https://doi.org/10.3390/s23198329}
}

@article{kim2022joint,
  author = {Jung-Yeong Kim and Jung-San Cho and Jin-Hyeon Kim and Jin-Tak Kim and Sang-Chul Han and Sang-Shin Park and Han-Ul Yoon},
  title = {Spine-like Joint Link Mechanism to Design Wearable Assistive Devices},
  journal = {Sensors},
  volume = {22},
  number = {6},
  year = {2022},
  note = {Art. no. 2314},
  doi = {10.3390/s22062314},
  url = {https://doi.org/10.3390/s22062314}
}

@article{markopoulos2020,
  author = {Panos Markopoulos and Qi Wang and Oscar Tomico and Bruna Goveia da Rocha and Martijn ten Bh{\"o}mer and Luca Giacolini and Mantas Palaima and Nita Virtala},
  title = {Actuating wearables for motor skill learning: a constructive design research perspective},
  journal = {Design for Health},
  volume = {4},
  number = {2},
  pages = {231--251},
  year = {2020},
  doi = {10.1080/24735132.2020.1807154},
  url = {https://doi.org/10.1080/24735132.2020.1807154}
}

@inproceedings{sivamani2026r1,
  author = {C. Sivamani and S. Sijo and A. V and S. V and H. V},
  title = {Smart Orthotic Brace for Scoliosis Using {IoT} and Sensors},
  booktitle = {Proc. Int. Conf. Sci. Technol. Eng. Manag. (ICSTEM)},
  pages = {1--9},
  publisher = {IEEE},
  year = {2026},
  doi = {10.1109/icstem68144.2026.11735669},
  url = {https://doi.org/10.1109/icstem68144.2026.11735669}
}

@inproceedings{lee2025r3,
  author = {J. H. Lee and Y. Z. Chong and S. C. Chan},
  title = {Development of a Strap-Based Active Back-Support Exoskeleton for Static Postural Sway Correction},
  booktitle = {Proc. IEEE Region 10 Conf. (TENCON)},
  pages = {1564--1568},
  publisher = {IEEE},
  year = {2025},
  doi = {10.1109/tencon66050.2025.11375550},
  url = {https://doi.org/10.1109/tencon66050.2025.11375550}
}

@article{yoon2023r9,
  author = {S. Yoon and S. Lee and J. Song and Y. Jeong and J. Kim and S. Park and S. Han and J. T. Kim and J. Kim and H. R. Choi and J. Cho},
  title = {Designing a Bow-Inspired Rigidable Exosuit for Adaptive Support},
  journal = {IEEE Robotics and Automation Letters},
  volume = {8},
  number = {11},
  pages = {7328--7335},
  year = {2023},
  doi = {10.1109/lra.2023.3315562},
  url = {https://doi.org/10.1109/lra.2023.3315562}
}

@article{paezgranados2021r12,
  author = {D. Paez-Granados and T. Yamamoto and H. Kadone and K. Suzuki},
  title = {Passive Flow Control for Series Inflatable Actuators: Application on a Wearable Soft-Robot for Posture Assistance},
  journal = {IEEE Robotics and Automation Letters},
  volume = {6},
  number = {3},
  pages = {4891--4898},
  year = {2021},
  doi = {10.1109/lra.2021.3070297},
  url = {https://doi.org/10.1109/lra.2021.3070297}
}

@article{albaak2026r25,
  author = {Al-baak, Hazim A. and AL-Sawaff, Zaid H. and Kandemirli, Fatma},
  title = {A Wearable Smart Belt Using Threshold-Based Machine Learning Algorithm to Evaluate Posture Risks and Implement Active Correction in Dental Practitioners},
  journal = {Journal of Engineering},
  volume = {2026},
  number = {1},
  year = {2026},
  note = {Art. no. 7250100},
  doi = {10.1155/je/7250100},
  url = {https://doi.org/10.1155/je/7250100}
}

@inproceedings{okuda2025r26,
  author = {Okuda, Kohei and Nakamura, Takuto and Kuzuoka, Hideaki and Yamakoshi, Kohei and Suzuki, Yusuke},
  title = {A Method for Upper Body Posture Modification Using Skin Deformation Presentation on the Shoulders},
  booktitle = {Proc. IEEE World Haptics Conf. (WHC)},
  pages = {31--37},
  publisher = {IEEE},
  year = {2025},
  doi = {10.1109/whc64065.2025.11123192},
  url = {https://doi.org/10.1109/whc64065.2025.11123192}
}

@article{asadullah2021r33,
  author = {Asadullah, G. M. and Sabyrov, Nurbol and Kamal, M. A. S. and Ali, Md. Hazrat},
  title = {Design of a fluid-driven {3D} printed spinal posture corrector},
  journal = {Materials Today: Proceedings},
  volume = {44},
  pages = {1555--1559},
  year = {2021},
  doi = {10.1016/j.matpr.2020.11.774},
  url = {https://doi.org/10.1016/j.matpr.2020.11.774}
}

@article{wang2025r41,
  author = {Wang, Mingming and Xu, Linsen and Wang, Zhihuan and Zhu, Qi and Wu, Tao},
  title = {Motion Intention Prediction for Lumbar Exoskeletons Based on Attention-Enhanced {sEMG} Inference},
  journal = {Biomimetics},
  volume = {10},
  number = {9},
  year = {2025},
  note = {Art. no. 556},
  doi = {10.3390/biomimetics10090556},
  url = {https://doi.org/10.3390/biomimetics10090556}
}

@inproceedings{wang2025r42,
  author = {Wang, Lisheng and Xu, Linsen and Wang, Zhihuan and Ye, Liangzhi and Mei, Huan},
  title = {Design and Analysis of an Exoskeleton Robotic Actuator for Lumbar Spine Assisted Rehabilitation},
  editor = {Lan, Xuguang and Mei, Xuesong and Jiang, Caigui and Zhao, Fei and Tian, Zhiqiang},
  booktitle = {Intelligent Robotics and Applications: ICIRA 2024, Part III},
  series = {Lecture Notes in Computer Science},
  volume = {15203},
  pages = {235--248},
  publisher = {Springer},
  address = {Singapore},
  year = {2025},
  doi = {10.1007/978-981-96-0795-2_18},
  url = {https://doi.org/10.1007/978-981-96-0795-2_18}
}

@inproceedings{ali2021r43,
  author = {Ali, Athar and Fontanari, Vigilio and Fontana, Marco and Schmoelz, Werner},
  title = {Soft Active Dynamic Brace for Spinal Deformities},
  booktitle = {Proc. 14th Int. Joint Conf. Biomed. Eng. Syst. Technol. (BIOSTEC), vol. 1: BIODEVICES},
  pages = {169--174},
  publisher = {SCITEPRESS - Science and Technology Publications},
  year = {2021},
  doi = {10.5220/0010343301690174},
  url = {https://doi.org/10.5220/0010343301690174}
}

@inproceedings{tong2024r95,
  author = {Tong, Shuk Fan and Xie, Disheng and Lu, Hsuan Yu and Liang, Dezhi and Ye, Zhongping and Zhu, Kun and Tong, Kai-Yu},
  title = {The Effectiveness of Soft Brace With Pneumatic Muscles on Posture Alignment for Subjects With Postural Kyphosis: Pilot Study},
  booktitle = {Physical Ergonomics and Human Factors},
  volume = {147},
  pages = {138--147},
  publisher = {AHFE International},
  year = {2024},
  doi = {10.54941/ahfe1005186},
  url = {https://doi.org/10.54941/ahfe1005186}
}

@inproceedings{lee2024r100,
  author = {Lee, Garam and Sung, Eunho and Kim, Joowan and Park, Jaeheung and Kim, Keewon},
  title = {Development of Neutral Zone-based Lumbar Support Robotic Device Utilizing an Electroadhesive Clutch},
  booktitle = {Proc. 24th Int. Conf. Control Autom. Syst. (ICCAS)},
  pages = {184--186},
  publisher = {IEEE},
  year = {2024},
  doi = {10.23919/iccas63016.2024.10773219},
  url = {https://doi.org/10.23919/iccas63016.2024.10773219}
}

@article{kim2024r123,
  author = {Kim, Joowan and Cho, Woosup and Sim, Jaehoon and Kim, Keewon and Chung, Sungun and Park, Jaeheung},
  title = {Brace-Type Wearable Robot for Adaptive Lumbar Stabilization: A Pilot Experimental Study},
  journal = {IEEE Transactions on Medical Robotics and Bionics},
  volume = {6},
  number = {1},
  pages = {302--316},
  year = {2024},
  doi = {10.1109/tmrb.2024.3349606},
  url = {https://doi.org/10.1109/tmrb.2024.3349606}
}

@inproceedings{ahmed2026r124,
  author = {Ahmed, Hasna and Ahmed, Husna},
  title = {Towards Patient-Centered Rehabilitation: An Origami-Inspired Adaptive Spine Support Device with {AI}-Guided Therapy},
  booktitle = {ArtsIT, Interactivity and Game Creation: ArtsIT 2025, Part II},
  series = {Lecture Notes of the Institute for Computer Sciences, Social Informatics and Telecommunications Engineering},
  volume = {696},
  pages = {366--369},
  publisher = {Springer},
  year = {2026},
  doi = {10.1007/978-3-032-26999-7_25},
  url = {https://doi.org/10.1007/978-3-032-26999-7_25}
}

@inproceedings{yoshida2025r133,
  author = {Yoshida, Tomoya and Hashimoto, Takuya and Kobayashi, Hiroshi},
  title = {Clinical Applications and Efficacy of Muscle Suit},
  booktitle = {Proc. 18th Int. Conv. Rehabil. Eng. Assist. Technol. (i-CREATe)},
  pages = {1--4},
  publisher = {IEEE},
  year = {2025},
  doi = {10.1109/i-create67590.2025.11478095},
  url = {https://doi.org/10.1109/i-create67590.2025.11478095}
}

@incollection{chen2020r141,
  author = {Chen, Lumin and Li, Yihao and Han, Lina and Yuan, Liang and Sun, Yuxiang and Tang, Xiaolu},
  title = {Design and simulation of controllable soft drive for exoskeleton robot},
  booktitle = {Elderly Health Services and Remote Health Monitoring},
  series = {SpringerBriefs in Applied Sciences and Technology},
  pages = {41--51},
  publisher = {Springer},
  address = {Singapore},
  year = {2020},
  doi = {10.1007/978-981-15-7154-1_4},
  url = {https://doi.org/10.1007/978-981-15-7154-1_4}
}

@article{ali2022r148,
  author = {Ali, Athar and Fontanari, Vigilio and Schmölz, Werner and Agrawal, Sunil K.},
  title = {Active Soft Brace for Scoliotic Spine: A Finite Element Study to Evaluate in-Brace Correction},
  journal = {Robotics},
  volume = {11},
  number = {2},
  year = {2022},
  note = {Art. no. 37},
  doi = {10.3390/robotics11020037},
  url = {https://doi.org/10.3390/robotics11020037}
}

@inproceedings{govin2018r153,
  author = {Govin, Deven and Saenz, Luis and Athanasaki, Grigoria and Snyder, Laura},
  title = {Design and development of a soft robotic back orthosis},
  booktitle = {Proc. Design Med. Devices Conf. (DMD)},
  publisher = {American Society of Mechanical Engineers},
  year = {2018},
  note = {Art. no. V001T10A001},
  doi = {10.1115/dmd2018-6806},
  url = {https://doi.org/10.1115/dmd2018-6806}
}

@inproceedings{wei2024r162,
  author = {Wei, Ming and Zheng, Yang},
  title = {Design And Modeling Analysis of Wearable Waist Flexible Assisted Rehabilitation Training Robot},
  booktitle = {Proc. 6th Int. Symp. Robot. Intell. Manuf. Technol. (ISRIMT)},
  pages = {87--91},
  publisher = {IEEE},
  year = {2024},
  doi = {10.1109/isrimt63979.2024.10875146},
  url = {https://doi.org/10.1109/isrimt63979.2024.10875146}
}

@inproceedings{ye2023r163,
  author = {Ye, Zhongping and Yip, Joanne and Cheung, Jason P.Y. and Liang, Ruixin and Zhang, Jun and Li, Xiaolu and Tong, Raymond Kai-yu},
  title = {Posture Correction Girdle With Intelligent Padding System to Dynamically Adjust the Pressure Distribution to Correct the Scoliotic Spine},
  booktitle = {Healthcare and Medical Devices},
  volume = {79},
  pages = {12--20},
  publisher = {AHFE International},
  year = {2023},
  doi = {10.54941/ahfe1003468},
  url = {https://doi.org/10.54941/ahfe1003468}
}

@inproceedings{qin2026r205,
  author = {Qin, Yuhe and Ran, Zihe and Li, Xiyu and Fan, Min},
  title = {A Pneumatic, Adjustable-Buoyancy Wearable for Prenatal Water Activities},
  booktitle = {Proc. Extended Abstracts CHI Conf. Human Factors Comput. Syst. (CHI EA)},
  pages = {1--8},
  publisher = {ACM},
  year = {2026},
  doi = {10.1145/3772363.3799369},
  url = {https://doi.org/10.1145/3772363.3799369}
}

@inproceedings{chen2026r210,
  author = {Chen, Yuanhao and Khatavkar, Rohan and Nayak, Soubhagya and Sun, Jiefeng and Lee, Hyunglae},
  title = {Impact of a Soft Wearable Back-Support Device on Postural Stability During Trip-Like Perturbations},
  booktitle = {Proc. 11th IEEE RAS/EMBS Int. Conf. Biomed. Robot. Biomechatronics (BioRob)},
  pages = {259--264},
  publisher = {IEEE},
  year = {2026},
  doi = {10.1109/biorob66782.2026.11681795},
  url = {https://doi.org/10.1109/biorob66782.2026.11681795}
}

@article{koo2025r211,
  author = {Koo, Sumin and Cho, Hyeon-Seon and Song, Jeehyun and Lee, Gayeon and Cho, Yumin and Chang, Shinwon and Choi, Yeongjin and Kim, Yeojin Claire and Chung, Jiwon and Park, Yong-Lae},
  title = {Development of a soft wearable robotic garment with fabric-based pneumatic artificial muscles for muscle support and postural alignment},
  journal = {Fashion and Textiles},
  volume = {12},
  number = {1},
  year = {2025},
  note = {Art. no. 37},
  doi = {10.1186/s40691-025-00445-8},
  url = {https://doi.org/10.1186/s40691-025-00445-8}
}

@article{yang2025lumbar,
  author = {Yang, Seungwon and Yang, Gayoung and Kim, Daeun and Wui, Seong Hyun and Park, Seung Won and Kang, Brian Byunghyun},
  title = {Development of Intelligent Soft Wearable Lumbar Support Robot for Flat Back Syndrome},
  journal = {International Journal of Control, Automation and Systems},
  volume = {23},
  number = {4},
  pages = {1147--1156},
  year = {2025},
  doi = {10.1007/s12555-024-0538-4},
  url = {https://doi.org/10.1007/s12555-024-0538-4}
}

@inproceedings{alqurnawi2026r218,
  author = {Al-Qurnawi, Huda and Al-Ibadi, Alaa},
  title = {Development of Sliding Mode Control for Pneumatic Muscle Actuators in Back Support},
  booktitle = {Proc. Int. Conf. Sustain. Eng. Digit. Innov. (ICSEDI)},
  pages = {1--8},
  publisher = {IEEE},
  year = {2026},
  doi = {10.1109/icsedi66420.2026.11568402},
  url = {https://doi.org/10.1109/icsedi66420.2026.11568402}
}

@inproceedings{lei2024r220,
  author = {Lei, Qiwen Emma and Chen, Zhaolong and Cheung, Kenneth Man Chee and Tong, Kai-Yu and Cheung, Mei-Chun and Yick, Kit-Lun and Tse, Chi Yung and Yip, Joanne},
  title = {Development of Intelligent Nighttime Brace With Smart Padding to Treat Adolescent Idiopathic Scoliosis},
  booktitle = {Human Factors in Design, Engineering, and Computing},
  volume = {159},
  pages = {1351--1359},
  publisher = {AHFE International},
  year = {2024},
  doi = {10.54941/ahfe1005702},
  url = {https://doi.org/10.54941/ahfe1005702}
}

@inproceedings{uyvico2022r222,
  author = {Uyvico, Francisco L. and Gerial, Excel Troy A. and Gonzales, Lean Gerald B. and Natividad, Dominic C. and Ventic, Wilson L.},
  title = {Attachable Exoskeletal Pressure Sensor Based Backpack Using Selsyn Control for Postural Correction},
  booktitle = {AIP Conf. Proc.},
  volume = {2502},
  publisher = {AIP Publishing},
  year = {2022},
  note = {Art. no. 040002},
  doi = {10.1063/5.0109734},
  url = {https://doi.org/10.1063/5.0109734}
}

@inproceedings{shi2025r229,
  author = {Shi, Guanglin and Ai, Zipeng and Wang, Wenfeng and Zhu, Jiale and Peng, Weijie and Cheng, Yi},
  title = {Intelligent Spinal Orthosis Design Based on {Kei5} and {HBuilder}},
  booktitle = {Proc. 5th Int. Conf. Comput. Sci., Electron. Inf. Eng. Intell. Control Technol. (CEI)},
  pages = {929--933},
  publisher = {IEEE},
  year = {2025},
  doi = {10.1109/cei66465.2025.11398674},
  url = {https://doi.org/10.1109/cei66465.2025.11398674}
}

@inproceedings{gan2025r232,
  author = {Gan, Chun and Liu, Xiaomin and Zhao, Yu and Li, Jiahao and Zhao, Ruiqin and Duan, Haochen},
  title = {Design Research on an Intelligent Orthotic Brace System for Idiopathic Scoliosis},
  booktitle = {Proc. IEEE 3rd Int. Conf. Comput., Vis. Intell. Technol. (ICCVIT)},
  pages = {1--5},
  publisher = {IEEE},
  year = {2025},
  doi = {10.1109/iccvit67848.2025.11391406},
  url = {https://doi.org/10.1109/iccvit67848.2025.11391406}
}

@article{lee2022r234,
  author = {Lee, Dongun and Kim, Sunghun and Park, Hyeong-Jin and Kim, Seonwoo and Shin, Dongjun},
  title = {A Spine Assistive Robot With a Routed Twisted String Actuator and a Flat-Back Alleviation Mechanism for Lumbar-Degenerative Flat Back},
  journal = {IEEE/ASME Transactions on Mechatronics},
  volume = {27},
  number = {6},
  pages = {5185--5196},
  year = {2022},
  doi = {10.1109/tmech.2022.3175298},
  url = {https://doi.org/10.1109/tmech.2022.3175298}
}

@inproceedings{zhu2025r236,
  author = {Zhu, Jiale and Shi, Guanglin and Wang, Wenfeng and Ai, Zipeng and Peng, Weijie and Cheng, Yi},
  title = {Research on Intelligent Scoliosis Orthoses},
  booktitle = {Proc. 5th Int. Conf. Comput. Sci., Electron. Inf. Eng. Intell. Control Technol. (CEI)},
  pages = {892--895},
  publisher = {IEEE},
  year = {2025},
  doi = {10.1109/cei66465.2025.11398587},
  url = {https://doi.org/10.1109/cei66465.2025.11398587}
}

@article{asadullah2022r243,
  author = {Asadullah, G.M. and Ali, Hazrat and Hashikura, Kotaro and Kamal, Md Abdus Samad and Yamada, Kou},
  title = {Development of an Automatic Air-Driven {3D}-Printed Spinal Posture Corrector},
  journal = {Actuators},
  volume = {11},
  number = {7},
  year = {2022},
  note = {Art. no. 184},
  doi = {10.3390/act11070184},
  url = {https://doi.org/10.3390/act11070184}
}

@article{ali2022r248,
  author = {Ali, Athar and Fontanari, Vigilio and Schmoelz, Werner and Fontana, Marco},
  title = {Actuator and Contact Force Modeling of an Active Soft Brace for Scoliosis},
  journal = {Bioengineering},
  volume = {9},
  number = {7},
  year = {2022},
  note = {Art. no. 303},
  doi = {10.3390/bioengineering9070303},
  url = {https://doi.org/10.3390/bioengineering9070303}
}

@inproceedings{yase2021r250,
  author = {Yase, Hayato and Sasaki, Daisuke and Kadowaki, Jun and Kimura, Taiga},
  title = {Consideration about Structure of Gait Motion Assist Device for Trunk Using {McKibben} Type Pneumatic Artificial Muscle},
  booktitle = {Proc. IEEE/SICE Int. Symp. Syst. Integr. (SII)},
  pages = {351--356},
  publisher = {IEEE},
  year = {2021},
  doi = {10.1109/ieeeconf49454.2021.9382615},
  url = {https://doi.org/10.1109/ieeeconf49454.2021.9382615}
}

@article{lakshmi2018r260,
  author = {Mohana Lakshmi, A. and Jofiny, Sharon and Sindhuja, P. and Jason Jebasingh, G.V. and Suresh Chander Kapali, B.},
  title = {Treatment for scoliosis using pneumatic control system},
  journal = {International Journal of Engineering and Technology},
  volume = {7},
  number = {2.24},
  pages = {1--3},
  year = {2018},
  doi = {10.14419/ijet.v7i2.24.11957},
  url = {https://doi.org/10.14419/ijet.v7i2.24.11957}
}

@article{yamamoto2019balance,
  author = {Masataka Yamamoto and Yusuke Kishishita and Koji Shimatani and Yuichi Kurita},
  title = {Development of New Soft Wearable Balance Exercise Device Using Pneumatic Gel Muscles},
  journal = {Applied Sciences},
  volume = {9},
  number = {15},
  year = {2019},
  note = {Art. no. 3108},
  doi = {10.3390/app9153108},
  url = {https://doi.org/10.3390/app9153108}
}

@article{yamamoto2023reactive,
  author = {Masataka Yamamoto and Koji Shimatani and Daiki Yoshikawa and Taku Washida and Hiroshi Takemura},
  title = {Perturbation-Based Balance Exercise Using a Wearable Device to Improve Reactive Postural Control},
  journal = {IEEE Journal of Translational Engineering in Health and Medicine},
  volume = {11},
  pages = {515--522},
  year = {2023},
  doi = {10.1109/jtehm.2023.3310503},
  url = {https://doi.org/10.1109/jtehm.2023.3310503}
}

@article{coada2025,
  author = {Alexandru-Dumitrel Coad{\u{a}} and Matei-Gabriel Ghiorghie and Cătălin-Marian Orzan and Cristina-Maria Biriș and Dan-Mihai Rusu},
  title = {Design and Development of Spinal Posture Corrector Using {McKibben} Artificial Muscles},
  journal = {Robotica \& Management},
  volume = {30},
  number = {2},
  pages = {4--8},
  year = {2025},
  doi = {10.24193/rm.2025.2.1},
  url = {https://doi.org/10.24193/rm.2025.2.1}
}

@article{yoshida2018corset,
  author = {Michihiro Yoshida and Takayuki Tanaka and Yoshio Tsuchiya and Takashi Kusaka},
  title = {Reducing Lumbar Load with Active Corset},
  journal = {Journal of Robotics and Mechatronics},
  volume = {30},
  number = {5},
  pages = {740--751},
  year = {2018},
  doi = {10.20965/jrm.2018.p0740},
  url = {https://doi.org/10.20965/jrm.2018.p0740}
}

@article{yoshida2022pelvic,
  author = {Michihiro Yoshida and Takayuki Tanaka and Yoshio Tsuchiya},
  title = {Modeling Joint Stiffness Change by Pelvic Tightening Based on Pelvic Alignment},
  journal = {Biomechanics},
  volume = {2},
  number = {2},
  pages = {264--280},
  year = {2022},
  doi = {10.3390/biomechanics2020021},
  url = {https://doi.org/10.3390/biomechanics2020021}
}

@inproceedings{ramasamy2022balance,
  author = {Priyanka Ramasamy and Masato Hamada and Swagata Das and Yuichi Kurita},
  title = {Human balance ability assessment through Pneumatic Gel Muscle ({PGM})-based Augmentation},
  booktitle = {Proc. Augmented Humans (AH)},
  pages = {162--169},
  publisher = {ACM},
  year = {2022},
  doi = {10.1145/3519391.3519407},
  url = {https://doi.org/10.1145/3519391.3519407}
}

@article{nakai2023balance,
  author = {Yuki Nakai and Takara Kijimuta and Yasufumi Takeshita and Ryoji Kiyama and Sota Araki and Takasuke Miyazaki and Masayuki Kawada},
  title = {Effects of external abdominal pressure support on dynamic balance: A randomized crossover study},
  journal = {Sports},
  volume = {11},
  number = {11},
  year = {2023},
  note = {Art. no. 217},
  doi = {10.3390/sports11110217},
  url = {https://doi.org/10.3390/sports11110217}
}

@article{nakai2025lifting,
  author = {Yuki Nakai and Yasufumi Takeshita},
  title = {Effects of a Pneumatic External Abdominal Pressure Assist Belt on Trunk and Lower Limb Muscle Activity and Joint Kinematics During Lifting Tasks},
  journal = {Applied Sciences},
  volume = {15},
  number = {20},
  year = {2025},
  note = {Art. no. 10897},
  doi = {10.3390/app152010897},
  url = {https://doi.org/10.3390/app152010897}
}

@article{kermavnar2021back,
  author = {Kermavnar, Tja{\v{s}}a and de Vries, Aijse W. and de Looze, Michiel P. and O'Sullivan, Leonard W.},
  title = {Effects of industrial back-support exoskeletons on body loading and user experience: an updated systematic review},
  journal = {Ergonomics},
  volume = {64},
  number = {6},
  pages = {685--711},
  year = {2021},
  doi = {10.1080/00140139.2020.1870162},
  url = {https://doi.org/10.1080/00140139.2020.1870162}
}

@article{inDean1,
  author = {Dean, C. and Shepherd, R. and Adams, R.},
  title = {Sitting balance I: trunk-arm coordination and the contribution of the lower limbs during self-paced reaching in sitting},
  journal = {Gait \& Posture},
  volume = {10},
  number = {2},
  pages = {135--146},
  year = {1999},
  doi = {10.1016/S0966-6362(99)00026-0},
  url = {https://doi.org/10.1016/S0966-6362(99)00026-0}
}

@article{inMassion,
  author = {Massion, J.},
  title = {Movement, posture and equilibrium: interaction and coordination},
  journal = {Progress in Neurobiology},
  volume = {38},
  number = {1},
  pages = {35--56},
  year = {1992},
  doi = {10.1016/0301-0082(92)90034-C},
  url = {https://doi.org/10.1016/0301-0082(92)90034-C}
}

@article{inHorak,
  author = {Horak, Fay B.},
  title = {Postural orientation and equilibrium: what do we need to know about neural control of balance to prevent falls?},
  journal = {Age and Ageing},
  volume = {35},
  number = {Suppl. 2},
  pages = {ii7--ii11},
  year = {2006},
  doi = {10.1093/ageing/afl077},
  url = {https://doi.org/10.1093/ageing/afl077}
}

@article{inVerheyden06,
  author = {Verheyden, G. and Vereeck, L. and Truijen, S. and Troch, M. and Herregodts, I. and Lafosse, C. and Nieuwboer, A. and De Weerdt, W.},
  title = {Trunk performance after stroke and the relationship with balance, gait and functional ability},
  journal = {Clinical Rehabilitation},
  volume = {20},
  number = {5},
  pages = {451--458},
  year = {2006},
  doi = {10.1191/0269215505cr955oa},
  url = {https://doi.org/10.1191/0269215505cr955oa}
}

@article{inVerheyden07,
  author = {Verheyden, G. and Nieuwboer, A. and De Wit, L. and Feys, H. and Schuback, B. and Baert, I. and Jenni, W. and Schupp, W. and Thijs, V. and De Weerdt, W.},
  title = {Trunk performance after stroke: an eye catching predictor of functional outcome},
  journal = {Journal of Neurology, Neurosurgery \& Psychiatry},
  volume = {78},
  number = {7},
  pages = {694--698},
  year = {2007},
  doi = {10.1136/jnnp.2006.101642},
  url = {https://doi.org/10.1136/jnnp.2006.101642}
}

@article{inThijs,
  author = {Thijs, L. and Voets, E. and Denissen, S. and Mehrholz, J. and Elsner, B. and Lemmens, R. and Verheyden, G. S. A. F.},
  title = {Trunk training following stroke},
  journal = {Cochrane Database of Systematic Reviews},
  volume = {2023},
  number = {3},
  pages = {CD013712},
  year = {2023},
  doi = {10.1002/14651858.CD013712.pub2},
  url = {https://doi.org/10.1002/14651858.CD013712.pub2}
}

@article{inWeinstein,
  author = {Weinstein, Stuart L. and Dolan, Lori A. and Wright, James G. and Dobbs, Matthew B.},
  title = {Effects of bracing in adolescents with idiopathic scoliosis},
  journal = {New England Journal of Medicine},
  volume = {369},
  number = {16},
  pages = {1512--1521},
  year = {2013},
  doi = {10.1056/NEJMoa1307337},
  url = {https://doi.org/10.1056/NEJMoa1307337}
}

@article{inLuo,
  author = {Luo, Changliang and Wu, Huidong and Liu, Wei and Luo, Yuyan and Jie, Yi and Ma, Christina Zong-Hao and Wong, Mansang},
  title = {The Biomechanics of Spinal Orthoses for Adolescent Idiopathic Scoliosis: A Systematic Review of the Controlling Forces},
  journal = {Bioengineering},
  volume = {11},
  number = {12},
  year = {2024},
  note = {Art. no. 1242},
  doi = {10.3390/bioengineering11121242},
  url = {https://doi.org/10.3390/bioengineering11121242}
}

@article{inThalman,
  author = {Thalman, Carly and Artemiadis, Panagiotis},
  title = {A review of soft wearable robots that provide active assistance: Trends, common actuation methods, fabrication, and applications},
  journal = {Wearable Technologies},
  volume = {1},
  year = {2020},
  note = {Art. no. e3},
  doi = {10.1017/wtc.2020.4},
  url = {https://doi.org/10.1017/wtc.2020.4}
}

@article{inXiloyannis,
  author = {Xiloyannis, Michele and Alicea, Ryan and Georgarakis, Anna-Maria and Haufe, Florian L. and Wolf, Peter and Masia, Lorenzo and Riener, Robert},
  title = {Soft Robotic Suits: State of the Art, Core Technologies, and Open Challenges},
  journal = {IEEE Transactions on Robotics},
  volume = {38},
  number = {3},
  pages = {1343--1362},
  year = {2022},
  doi = {10.1109/TRO.2021.3084466},
  url = {https://doi.org/10.1109/TRO.2021.3084466}
}

@article{inToxiri,
  author = {Toxiri, Stefano and Näf, Matthias B. and Lazzaroni, Maria and Fernández, Jorge and Sposito, Matteo and Poliero, Tommaso and Monica, Luigi and Anastasi, Sara and Caldwell, Darwin G. and Ortiz, Jesús},
  title = {Back-support exoskeletons for occupational use: An overview of technological advances and trends},
  journal = {IISE Transactions on Occupational Ergonomics and Human Factors},
  volume = {7},
  number = {3--4},
  pages = {237--249},
  year = {2019},
  doi = {10.1080/24725838.2019.1626303},
  url = {https://doi.org/10.1080/24725838.2019.1626303}
}

@article{inYandell,
  author = {Yandell, Matthew B. and Quinlivan, Brendan T. and Popov, Dmitry and Walsh, Conor and Zelik, Karl E.},
  title = {Physical interface dynamics alter how robotic exosuits augment human movement: implications for optimizing wearable assistive devices},
  journal = {Journal of NeuroEngineering and Rehabilitation},
  volume = {14},
  number = {1},
  year = {2017},
  note = {Art. no. 40},
  doi = {10.1186/s12984-017-0247-9},
  url = {https://doi.org/10.1186/s12984-017-0247-9}
}

@article{inPesenti,
  author = {Pesenti, Mattia and Antonietti, Alberto and Gandolla, Marta and Pedrocchi, Alessandra},
  title = {Towards a Functional Performance Validation Standard for Industrial Low-Back Exoskeletons: State of the Art Review},
  journal = {Sensors},
  volume = {21},
  number = {3},
  year = {2021},
  note = {Art. no. 808},
  doi = {10.3390/s21030808},
  url = {https://doi.org/10.3390/s21030808}
}

@article{inMunn,
  author = {Munn, Zachary and Peters, Micah D. J. and Stern, Cindy and Tufanaru, Catalin and McArthur, Alexa and Aromataris, Edoardo},
  title = {Systematic review or scoping review? Guidance for authors when choosing between a systematic or scoping review approach},
  journal = {BMC Medical Research Methodology},
  volume = {18},
  number = {1},
  year = {2018},
  note = {Art. no. 143},
  doi = {10.1186/s12874-018-0611-x},
  url = {https://doi.org/10.1186/s12874-018-0611-x}
}

@article{mak2021orthoses,
  author = {Mak, Siu Kei David and Accoto, Dino},
  title = {Review of Current Spinal Robotic Orthoses},
  journal = {Healthcare},
  volume = {9},
  number = {1},
  year = {2021},
  note = {Art. no. 70},
  doi = {10.3390/healthcare9010070},
  url = {https://doi.org/10.3390/healthcare9010070}
}

@article{battis2024spine,
  author = {Battis, Aurora and Norrie, Jarrett P. and McMaster, Hannah and Beaudette, Shawn M.},
  title = {Wearable technology mediated biofeedback to modulate spine motor control: a scoping review},
  journal = {BMC Musculoskeletal Disorders},
  volume = {25},
  number = {1},
  year = {2024},
  note = {Art. no. 770},
  doi = {10.1186/s12891-024-07867-3},
  url = {https://doi.org/10.1186/s12891-024-07867-3}
}

@article{hicks2015validation,
  author = {Hicks, Jennifer L. and Uchida, Thomas K. and Seth, Ajay and Rajagopal, Apoorva and Delp, Scott L.},
  title = {Is My Model Good Enough? Best Practices for Verification and Validation of Musculoskeletal Models and Simulations of Movement},
  journal = {Journal of Biomechanical Engineering},
  volume = {137},
  number = {2},
  year = {2015},
  note = {Art. no. 020905},
  doi = {10.1115/1.4029304},
  url = {https://doi.org/10.1115/1.4029304}
}

@article{baltrusch2020perspectives,
  author = {Baltrusch, Saskia J. and Houdijk, Han and van Die{\"e}n, Jaap H. and van Bennekom, Coen A. M. and de Kruif, Anja J. T. C. M.},
  title = {Perspectives of End Users on the Potential Use of Trunk Exoskeletons for People With Low-Back Pain: A Focus Group Study},
  journal = {Human Factors},
  volume = {62},
  number = {3},
  pages = {365--376},
  year = {2020},
  doi = {10.1177/0018720819885788},
  url = {https://doi.org/10.1177/0018720819885788}
}

@article{massardi2022interaction,
  author = {Massardi, Stefano and Rodriguez-Cianca, David and Pinto-Fernandez, David and Moreno, Juan C. and Lancini, Matteo and Torricelli, Diego},
  title = {Characterization and Evaluation of Human--Exoskeleton Interaction Dynamics: A Review},
  journal = {Sensors},
  volume = {22},
  number = {11},
  year = {2022},
  note = {Art. no. 3993},
  doi = {10.3390/s22113993},
  url = {https://doi.org/10.3390/s22113993}
}

@article{ingraham2023preference,
  author = {Ingraham, Kimberly A. and Tucker, Maegan and Ames, Aaron D. and Rouse, Elliott J. and Shepherd, Max K.},
  title = {Leveraging user preference in the design and evaluation of lower-limb exoskeletons and prostheses},
  journal = {Current Opinion in Biomedical Engineering},
  volume = {28},
  year = {2023},
  note = {Art. no. 100487},
  doi = {10.1016/j.cobme.2023.100487},
  url = {https://doi.org/10.1016/j.cobme.2023.100487}
}

@article{medrano2023economic,
  author = {Medrano, Roberto Leo and Thomas, Gray C. and Margolin, Drew and Rouse, Elliott J.},
  title = {The economic value of augmentative exoskeletons and their assistance},
  journal = {Communications Engineering},
  volume = {2},
  number = {1},
  year = {2023},
  note = {Art. no. 43},
  doi = {10.1038/s44172-023-00091-2},
  url = {https://doi.org/10.1038/s44172-023-00091-2}
}

@article{tervonen2023benefitrisk,
  author = {Tervonen, Tommi and Veldwijk, Jorien and Payne, Katherine and Ng, Xinyi and Levitan, Bennett and Lackey, Leila G. and Marsh, Kevin and Thokala, Praveen and Pignatti, Francesco and Donnelly, Anne and Ho, Martin},
  title = {Quantitative Benefit-Risk Assessment in Medical Product Decision Making: A Good Practices Report of an {ISPOR} Task Force},
  journal = {Value in Health},
  volume = {26},
  number = {4},
  pages = {449--460},
  year = {2023},
  doi = {10.1016/j.jval.2022.12.006},
  url = {https://doi.org/10.1016/j.jval.2022.12.006}
}

@misc{who2023lowbackpain,
  author = {{World Health Organization}},
  title = {Low back pain},
  year = {2023},
  note = {Accessed: December 4, 2026},
  howpublished = {\url{https://www.who.int/news-room/fact-sheets/detail/low-back-pain/}}
}

@article{piyathilaka2026intelligent,
  author = {Piyathilaka, Lasitha and Jayawardena, Amal and Moratuwage, Diluka and Wang, Zhenglin and Wijayaraja, Jaliya Lakshan and Sul, Jung-Hoon},
  title = {Intelligent Soft Wearable Robots for Rehabilitation: A Review of Bioelectronic Sensing, Multimodal Sensor Fusion, and {AI}-Driven Control},
  journal = {Electronics},
  volume = {15},
  number = {22},
  year = {2026},
  note = {Art. no. 5355},
  doi = {10.3390/electronics15225355},
  url = {https://doi.org/10.3390/electronics15225355}
}

@article{davila2019mosar,
  author = {D{\'a}vila-Vilchis, Juana-Mariel and {LAZ-Avil{\'e}s} and {\'A}vila Vilchis, Juan Carlos and Vilchis-Gonz{\'a}lez, Adriana H.},
  title = {Design Methodology for Soft Wearable Devices---The {MOSAR} Case},
  journal = {Applied Sciences},
  volume = {9},
  number = {22},
  year = {2019},
  note = {Art. no. 4727},
  doi = {10.3390/app9224727},
  url = {https://doi.org/10.3390/app9224727}
}

@techreport{nasa2017systems,
  author = {Hirshorn, Steven R. and Voss, Linda D. and Bromley, Linda K.},
  title = {{NASA} Systems Engineering Handbook},
  number = {NASA/SP-2016-6105 Rev2},
  institution = {NASA},
  year = {2017},
  url = {https://ntrs.nasa.gov/citations/20170001761}
}

@article{lopreti2026benchmarking,
  author = {Lo Preti, Matteo and Nazeer, Muhammad Sunny and Pinskier, Josh and Howard, David and Laschi, Cecilia},
  title = {Design-for-Benchmarking in Soft Robotics: Navigating Component-System Dichotomy},
  journal = {Advanced Intelligent Systems},
  volume = {8},
  number = {7},
  year = {2026},
  note = {Art. no. e202600002},
  doi = {10.1002/aisy.202600002},
  url = {https://doi.org/10.1002/aisy.202600002}
}

@article{frances2020requirements,
  author = {Franc{\'e}s-Morcillo, Leire and Morer-Camo, Paz and Rodr{\'i}guez-Ferradas, Mar{\'i}a Isabel and Caz{\'o}n-Mart{\'i}n, Aitor},
  title = {Wearable Design Requirements Identification and Evaluation},
  journal = {Sensors},
  volume = {20},
  number = {9},
  year = {2020},
  note = {Art. no. 2599},
  doi = {10.3390/s20092599},
  url = {https://doi.org/10.3390/s20092599}
}

@techreport{iso14971_2019,
  author = {{International Organization for Standardization}},
  title = {Medical Devices---Application of Risk Management to Medical Devices},
  number = {ISO 14971:2019},
  institution = {International Organization for Standardization},
  year = {2019},
  url = {https://www.iso.org/standard/72704.html}
}

@techreport{iec60300_2024,
  author = {{International Electrotechnical Commission}},
  title = {Dependability Management---Part 1: Managing Dependability},
  number = {IEC 60300-1:2024},
  institution = {International Electrotechnical Commission},
  year = {2024},
  url = {https://webstore.iec.ch/en/publication/66489}
}

@techreport{iso15288_2023,
  author = {{ISO/IEC/IEEE}},
  title = {Systems and Software Engineering---System Life Cycle Processes},
  number = {ISO/IEC/IEEE 15288:2023},
  institution = {International Organization for Standardization},
  year = {2023},
  url = {https://www.iso.org/standard/81702.html}
}

@article{torricelli2020benchmarking,
  author = {Torricelli, Diego and
            Rodriguez-Guerrero, Carlos and
            Veneman, Jan F. and
            Crea, Simona and
            Briem, Kristin and
            Lenggenhager, Bigna and
            Beckerle, Philipp},
  title = {Benchmarking Wearable Robots: Challenges and
           Recommendations From Functional, User Experience,
           and Methodological Perspectives},
  journal = {Frontiers in Robotics and AI},
  volume = {7},
  year = {2020},
  note = {Art. no. 561774},
  doi = {10.3389/frobt.2020.561774},
  url = {https://doi.org/10.3389/frobt.2020.561774}
}

@misc{xie2022exospine,
  author = {Xie, Yutong and Pai, Yun Suen and Minamizawa, Kouta},
  title = {{ExoSpine}: Artificial Muscle-Driven Spine for Posture Correction},
  year = {2022},
  note = {Work-in-progress poster, EuroHaptics 2022, 3 pages},
  url = {https://yunsuenpai.com/assets/pdf/exospine.pdf}
}

@techreport{astmF3794fit2025,
  author      = {{ASTM International}},
  title       = {Standard Practice for Multivariate Fit and
                 Accommodation for Exoskeleton Manufacturers
                 and Designers},
  institution = {ASTM International},
  type        = {Standard},
  number      = {ASTM F3794-25},
  year        = {2025},
  url         = {https://store.astm.org/f3794-25.html}
}

@techreport{iso9241usability2018,
  author      = {{International Organization for Standardization}},
  title       = {Ergonomics of Human-System Interaction---Part 11:
                 Usability: Definitions and Concepts},
  institution = {International Organization for Standardization},
  type        = {Standard},
  number      = {ISO 9241-11:2018},
  year        = {2018},
  url         = {https://www.iso.org/standard/63500.html}
}

@techreport{isoiecguide51safety2014,
  author      = {{International Organization for Standardization}
                 and {International Electrotechnical Commission}},
  title       = {Safety Aspects---Guidelines for Their
                 Inclusion in Standards},
  institution = {ISO and IEC},
  type        = {Guide},
  number      = {ISO/IEC Guide 51:2014},
  year        = {2014},
  url         = {https://www.iso.org/standard/53940.html}
}

@misc{tandempatent,
  author       = {V. Vikas and C. Woods},
  title        = {Tensegrity-based exosuit},
  howpublished = {International Patent Application WO 2025/231295 A1},
  year         = {2025},
  month        = nov,
  note         = {Published 6 November 2025},
  url          = {https://patents.google.com/patent/WO2025231295A1/en}
}

\end{document}